\documentclass[10pt]{article}
\usepackage{amsmath,amssymb,fullpage,graphicx,color,comment}
\let\hat\widehat
\let\tilde\widetilde
\usepackage{float}

\usepackage[colorlinks,citecolor=blue,urlcolor=blue,linkcolor=blue,bookmarks=false]{hyperref}

\newtheorem{theorem}{Theorem}
\newtheorem{lemma}[theorem]{Lemma}

\newenvironment{proof}{{\bf Proof.}}{$\Box$}

\newcommand{\R}{\mbox{$\mathbb{R}$}}

\newcommand{\Pp}{\mathbb P}

\newcommand{\ind}{\mathbf 1}

\newcommand{\cS}{\mathcal S}

\newcommand{\norm}[1]{\left\lVert #1\right\rVert}

\newcommand{\E}{\mathbb E}

\newcommand{\op}{o_{\Pp}}
\newcommand{\Op}{O_{\Pp}}

\newcommand{\Hh}{\mathcal H^{d-1}}

\usepackage[authoryear,round]{natbib}
\renewcommand{\P}{\mbox{$\mathbb{P}$}}

\usepackage{tikz}
\usetikzlibrary{positioning,shapes.geometric,calc,shapes,arrows.meta,arrows,decorations.markings, external, trees}
\tikzstyle{Arrow} = [thick,decoration={markings,mark=at position 1 with {\arrow[thick]{latex}}},shorten >= 3pt, preaction = {decorate}]

\begin{document}

\begin{center}
{\Large\bf Causal Inference for Continuous Treatments\\
Without Positivity}\\
\bigskip
{Isabella Verdinelli and Larry Wasserman}\\
Department of Statistics and Data Science\\
Carnegie Mellon\\
December 24, 2026
\end{center}

\begin{quote}
{\em
Positivity is often invoked to identify causal effects, but 
sometimes this may fail especially with continuous treatments. 
When the conditional treatment density vanishes for some
covariate--treatment pairs, the mean potential outcome at 
a fixed treatment level is only partially identified. 
We characterize the sharp bounds on the causal effect under 
consistency, conditional exchangeability and bounded outcomes 
without imposing positivity. The plug-in estimate requires 
truncating the propensity score and has slow rates.
We show that conservative bounds, based on using smoothed 
truncation, lead to faster rates. We also consider a 
semiparametric approach that simplifies the problem of 
estimating the support of the distribution.
Locating the region where positivity fails is essential and this makes
estimation more difficult than usual.
}
\end{quote}

\section{Introduction}

Let $A$ be a continuously valued treatment, $X$ a vector of
confounders and $Y$ an outcome. 
Let $Y(a)$ denote the potential outcome,
that is, the value $Y$ would have if $A=a$.
The causal dose--response curve
$\psi(a)=\E[Y(a)]$
is identified under consistency, conditional exchangeability and
positivity.
The positivity condition requires that the density $\pi(a|x)$ of 
$A$ given $X$ be strictly positive. Under these conditions,
\begin{equation}
\psi(a) = \int \mu(x,a) dP_X(x)
\end{equation}
where $\mu(x,a) = \E[Y|X=x,A=a]$.

Let ${\cal S}_{X,A}$ denote the support of $(X,A)$,
let ${\cal S}_{X}$ denote the support of $X$ and
let ${\cal S}_{A}$ denote the support of $A$.
If ${\cal S}_{X,A}$ is a strict subset of
${\cal S}_X \times {\cal S}_A$
then positivity fails.
In this paper we show how to
construct bounds on causal effects
in such cases.
The case of binary treatments is studied in
\cite{susmann2025}.
The continuous case is similar but
has some extra complications.
To compute bounds one first has to locate the low
density regions.
This localization turns out to be the most difficult
part of the process and significantly affects the
estimators and the rates of convergence.

First, we characterize sharp
bounds on $\E[Y(a)]$.
Then we consider plugin estimation of these bounds.
There are indicator functions
in the estimand which makes it challenging to
get a central limit theorem and leads to slow rates.
As in \cite{susmann2025} and \cite{susmann2025}
we then bound the indicators with smooth functions.
This makes the bounds wider but the target becomes easier to 
estimate. \cite{susmann2025} used smoothed indicators to get 
pathwise differentiable estimands. With continuous $A$, pathwise
differentiability is not attainable. Instead, we smooth the 
indicators to obtain central limit theorems for the smoothed 
targets at a faster rate under the conditions of Section 
\ref{section::smoothed}.

The main takeaway of this paper is that to estimate bounds on 
the causal effect, we need to locate the set where the propensity 
score is zero and this drives the difficulty
of the problem. For convenience, we summarize some notation in 
Table \ref{table::notation}.

\begin{table}
\begin{center}
\begin{tabular}{ll}
Symbol & Meaning\\ \hline
$p(x)$ or $p_X(x)$ & marginal density of $X$\\
$f(x,a)$ & joint density of $(X,A)$\\
$\mu(x,a)$ & $\E[Y|X=x,A=a]$\\
$\pi(a|x)$ & density of $A$ given $X=x$\\
$r(x,a)$ & $\mu(x,a) f(x,a)$\\
${\cal S}_{X,A}$ & support of $(X,A)$\\
${\cal S}_X$ or $D$ & support of $X$\\
$K_X$, $K_A$ & kernels\\
$K_{X,b}(u)$ & $b^{-d} K_X(u/b)$\\
$K_{A,h}(u)$ & $h^{-1} K_A(u/h)$\\
$G_a$ & $ \{x\in {\cal S}_X:\ f(x,a) >0\}$\\
$B_a$ & $ \{x\in {\cal S}_X:\ x \notin G_a\}$\\
$\Gamma_v$ & $\{x:\ \pi(a|x)=v\}$\\
$G_{a,v,\delta}$ & $\{x:\ \pi(a|x) > v, p(x) > \delta\}$
\end{tabular}
\end{center}
\caption{\em Table of Notation}
\label{table::notation}
\end{table}

{\bf Related Work.}
The failure of positivity in causal inference is well studied
starting at least as far back as
\cite{rosenbaum1983}.
A good review of the problem is given in
\cite{petersen2011}.
See also
\cite{liu2025} and \cite{ju2019}.
\cite{kennedy2019, schindl2026}
showed that the problem can be avoided
if one estimates incremental effects rather than
the usual causal effects.
An alternative is to find bounds on causal effects.
\cite{susmann2025}
provides such bounds for binary treatments
assuming a bounded outcome.
This is the approach we consider here.
One can instead leverage
Lipschitz assumptions on regression functions as in
\cite{koo2026}.
Even when positivity holds, 
low propensity scores can create problems
and this is often dealt with by trimming as in
\cite{ma2020, branson2023}.
Our situation is different as
we have zero propensity over a non-neglible region
of the sample space so that the causal effect is not even identified.
Some comparisons of approaches for mitigating low propensity scores
when treatment is binary can be found in
\cite{matsouaka2024} and \cite{zhou2020}, for example.
Assuming binary treatment and known propensity,
\cite{ma2025} consider getting bounds on effects.
We treat the propensity as unknown which causes signficant
complications.

{\bf Outline.}
Section \ref{section::general}
reviews the problem of positivity
and explains why local smoothing methods
are useful in this setting.
In Section \ref{section::bounds}
we discuss estimation of the bounds on the causal effect.
We start with a plugin estimator 
in Section \ref{section::plugin}.
In Section \ref{section::smoothed}
we show how to get better rates by smoothing the indicator functions.
The most difficult part of estimating these bounds
is locating the region of the sample space
where the propensity score is zero.
To ease this burden, we consider a semiparametric method
for estimating the support of a distribution in Section \ref{section::semi}.
In Section \ref{section::examples}
we illustrate the approach with a synthetic example and
then an example involving the effect of pollution on mortality.
We conclude in Section \ref{section::conclusion}
where we discuss limitations and extensions.
The appendix contains proofs.

\begin{figure}[h]
\begin{center}
\includegraphics[scale=.4]{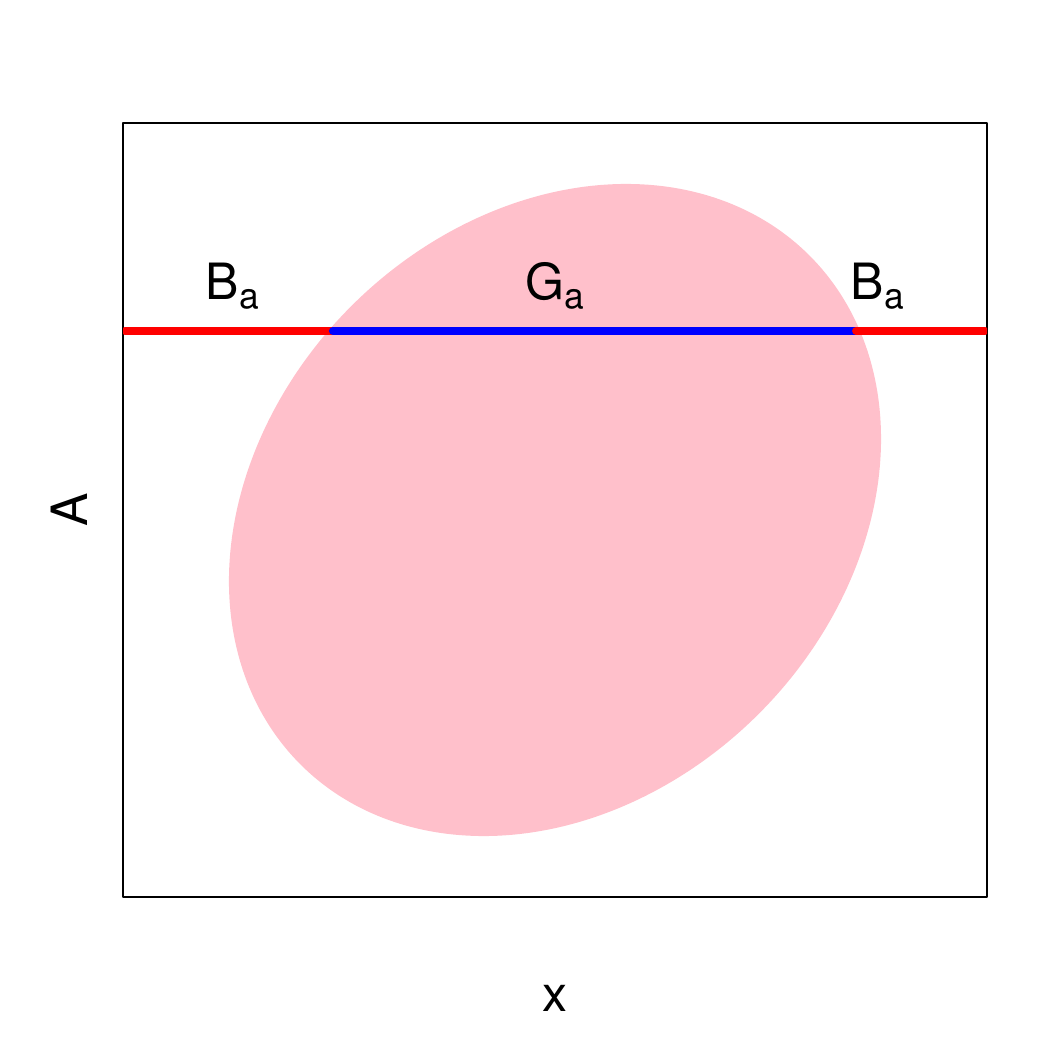}
\end{center}
\caption{\em The pink ellipse is the support of $(X,A)$.
For a fixed value of $a$, the red segment shows $G_a$ in the
positive-density interior, and the blue segments show $B_a$ outside it.
The regression function $\mu(x,a)$ is not identified for $x\in B_a$.}
\label{fig::geometry}
\end{figure}

\section{The Danger of Nonpositivity With Continuous Treatments}
\label{section::general}

Define $G_a=\{x\in{\cal S}_X:f(x,a)>0\}$ and
$B_a=\{x\in {\cal S_X} :\ x\notin G_a\}$.
Under the local continuity assumptions in Section \ref{section::bounds}, 
the regression $\mu(x,a)=\E(Y\mid X=x,A=a)$ is identified on $G_a$, but 
not on $B_a$. See Figure \ref{fig::geometry}. Hence, if $P(B_a)>0$,
then $\psi(a)$ is not identified. And yet, the effect of this zero density 
zone can easily go unnoticed. Consider the plugin estimator
\begin{equation}
\hat\psi(a) = \frac{1}{n}\sum_i \hat\mu(X_i,a).
\end{equation}
Many estimators $\hat\mu(x,a)$ will deliver an output even on 
$B_a$. Thus there may be hidden extrapolation bias.

\begin{figure}[h]
\begin{center}
\begin{tabular}{cc}
\includegraphics[scale=.30]{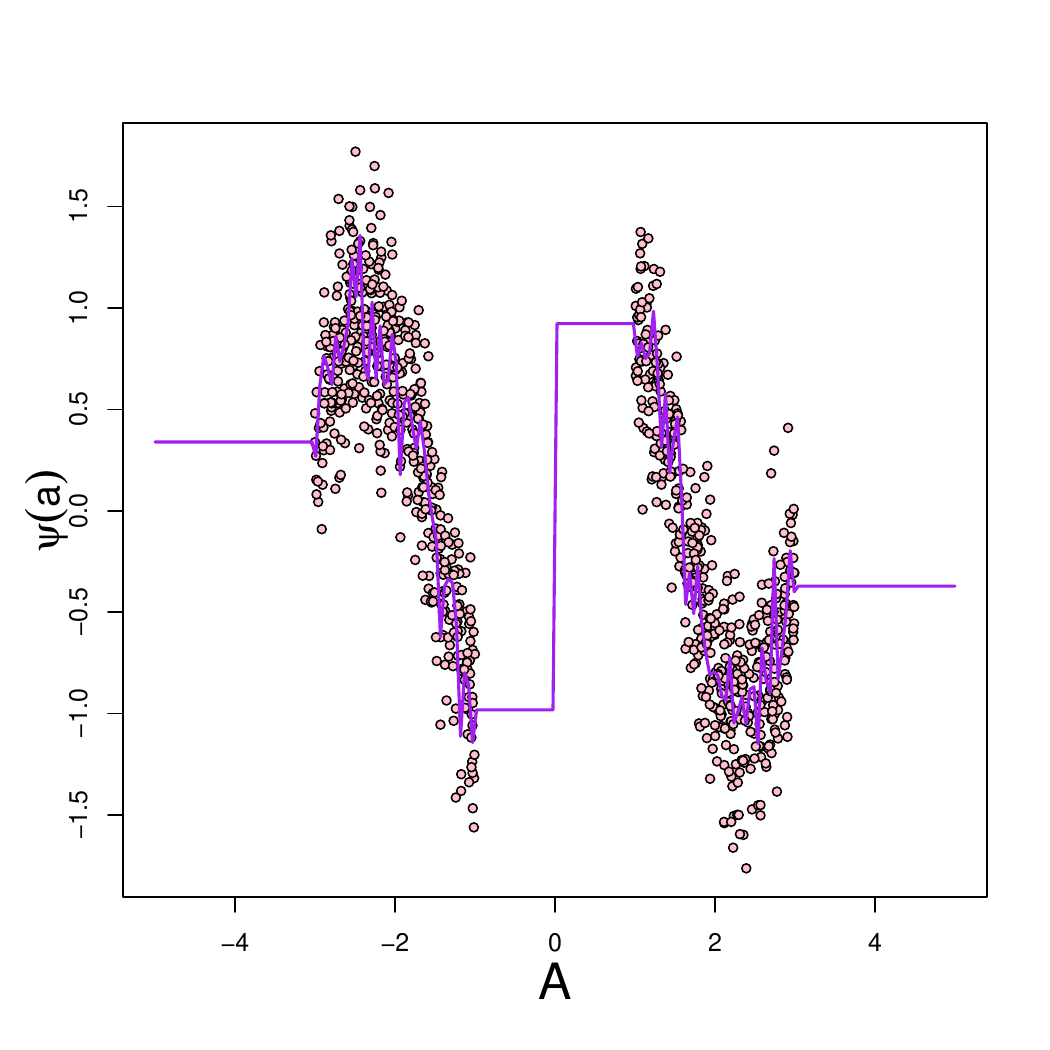} & 
\includegraphics[scale=.30]{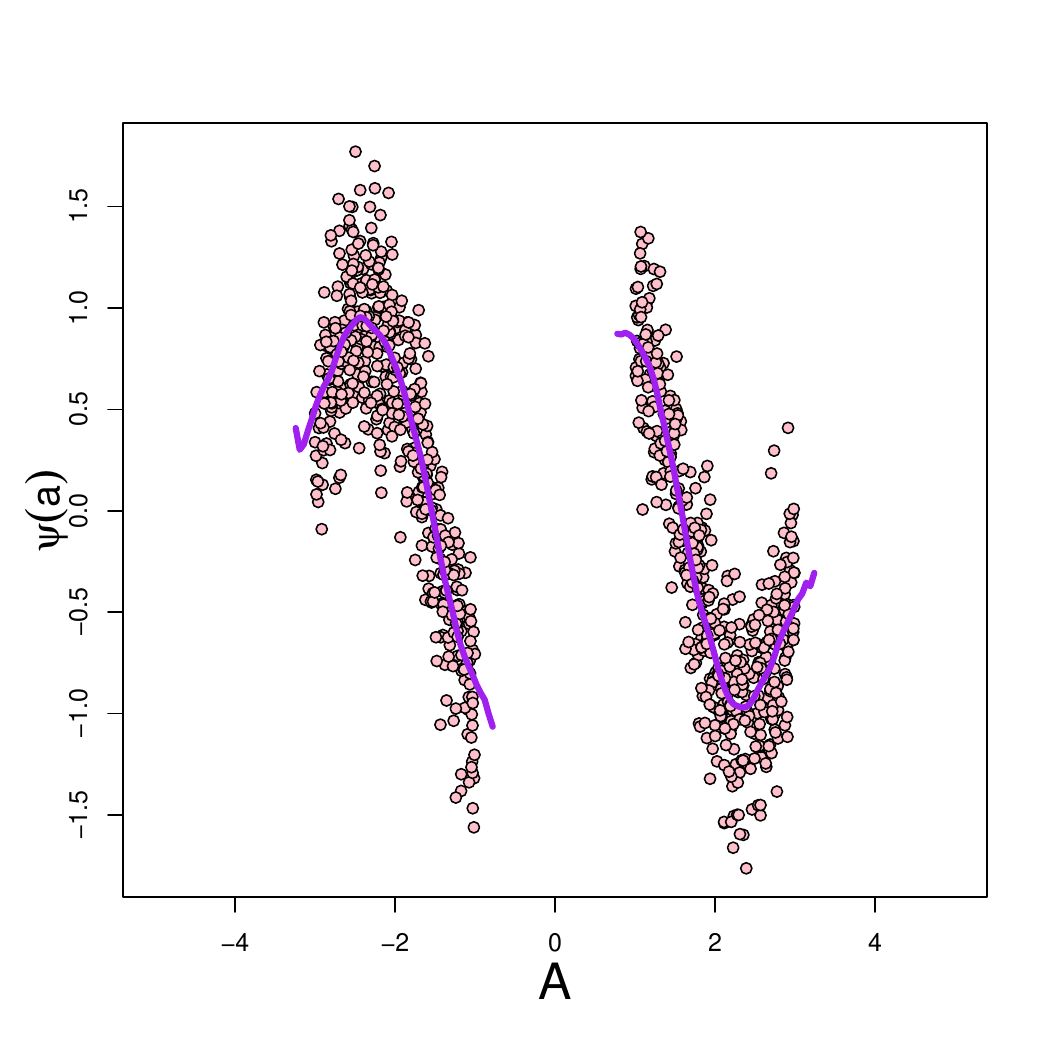}
\end{tabular}
\end{center}
\vspace{-.1in}
\caption{\em Left. A random forest estimator $\hat\mu(a)$ of a regression
function $\mu(a)$. Beyond the support of the data,
the estimator is constant
except for a large jump. Right. A kernel 
estimator $\hat\mu(a)$ 
Beyond the support of the data,
the estimator is not defined so we'll be aware
of the fact that non-identified region $B_a$ exists.}
\label{fig::Kernel}
\end{figure}

The left panel of
Figure \ref{fig::Kernel}
shows a one dimensional example 
for a treatment $A$ where $\hat\mu(a)$
is a random forest.
(In this example there is no $X$
so $\psi(a) = \mu(a)$.)
Beyond the left and right support of the data,
the estimator is constant.
While the estimate is biased in this region
it is a valid conservative estimate
in the sense that the derivative is 0
which underestimates the local causal effect 
$|\psi'(a)|$. In the gap where $A$ is near 0,
there is a large jump in $\mu(a)$ which could 
give the false impression of a large causal effect.
However, this jump has measure 0 so one might argue 
that the estimate is still conservative. But this 
is in one dimension. In the multivariate case,
$\hat\mu$ will not be constant
over $B_a$. Hence, the random forest will have
extrapolation bias  

that is hidden from the user. Similarly, neural nets
will deliver an estimate over zero density regions
with no warning about positivity violations
\citep{xu2020, kang2024}.

Now consider the kernel estimator
\begin{equation}
\hat\mu(x,a) = 
\frac{\sum_i Y_i K_h(Z_i-z)}{\sum_i K_h(Z_i-z)}
\end{equation}
where 
$Z_i = (X_i,A_i)$,
$z = (x,a)$ and $K_h$ is a kernel with compact support and bandwidth $h$.
At points $(x,a)$ strictly outside the joint support,
this estimate is not defined which
tells the user that the estimator is not defined.
See the right panel of Figure \ref{fig::Kernel}.


Similar comments apply to the
inverse probability weighted estimator
$\hat\psi(a) = n^{-1} \sum_i (Y_i K_h(A_i-a))/\hat\pi(a|X_i).$
In summary, when we are concerned about violations of positivity
it is safer to use local smoothing methods with compactly supported kernels
than random forests or neural nets.
Hence we use local smoothing
in the rest of the paper.

\section{Bounds}
\label{section::bounds}

Let 
$Z=(X,A,Y)$ where
$X\in\mathbb{R}^d$ are confounders,
$A\in\mathbb{R}$ is treatment and
$Y\in\mathbb{R}$ is the outcome.
We assume that $Y$ is bounded so
$m \leq Y \leq M$, with $m$ and $M$ known.
In Section \ref{section::conclusion},
we discuss the case where $Y$ is unbounded.
Let $Y(a)$ be the counterfactual value of $Y$ if
$A$ were set to $a$.
We are interested in estimating
$\psi(a) = \E[Y(a)]$.
The usual assumptions used in causal inference are:

(A1) Consistency: $Y = Y(A)$.

(A2) No unmeasured confounding: $Y(a)$ is independent of $A$ given $X$.

(A3) Positivity: 
Let $\pi(a|x)$ be the density of $A$ given $X$.
For each target dose $a$, assume $\pi(a|x)\geq\epsilon$ for $P_X$-almost every $x$, for some $\epsilon>0$.

As noted earlier,
under these conditions,
$\psi(a) = \int \mu(x,a) dP(x)$
where
$\mu(x,a) = \E[Y|X=x,A=a]$.
If positivity fails on a set of positive $P_X$-mass at the target dose,
$\psi(a)$ is generally only partially identified under the assumptions below.
In the rest of the paper,
we drop the positivity assumption (A3) above
but we add the following assumptions:

(A3$'$) $Y(a)\in[m,M]$ for all $a$.

(A4) 
$\pi(a|x)$ is continuous and
$\E[Y(a)\mid X=x]$ is continuous in $a$.

\bigskip

Before proceeding, we recall \cite{susmann2025} which inspired 
this work. In their case, $A$ is binary, and they show that, for every $\tau >0$,\textbf{}
the causal effect $\psi(1)-\psi(0)$ is bounded by
$$
L(\tau) \leq \psi(1)-\psi(0) \leq U(\tau)
$$
where
\begin{align*}
L(\tau) &= \E[\mu(X,1)I( \pi(1|X)>\tau ) - \mu(X,0)I( \pi(1|X) < 1-\tau )]-P(\pi(1|X)\geq 1-\tau )\\
U(\tau) &= \E[\mu(X,1)I( \pi(1|X)>\tau ) - \mu(X,0)I( \pi(1|X) < 1-\tau )]+P(\pi(1|X)\leq \tau ).
\end{align*}
These bounds are identified even if
$\psi(a)$ is not.
\cite{susmann2025} approximate
the indicator functions with smooth functions.
This widens the bounds slightly while permitting
estimating the bounds at a $n^{-1/2}$ rate.
They construct confidence bands around $L(\tau )$ and $U(\tau )$
and then choose $\tau$ that gives the narrowest bounds.

Turning to the continuous case,
our approach is similar but there are
additional complications.
Recall that the joint support
$\cS_{X,A}$ may be a strict subset of $R = {\cal S}_X \times {\cal S}_A$
as in Figure \ref{fig::geometry}.
Now
$$
\E[Y(a)] = \int_{\cal X} \mu(x,a) dP(x) =
\int_{G_a} \mu(x,a) dP(x) +
\int_{B_a} \mu(x,a) dP(x)
$$
where $G_a=\{x\in{\cal S}_X:f(x,a)>0\}$ and
$B_a={\cal S}_X\setminus G_a$
which are understood to be defined up to $P_X$-null sets.
The issue is that
$\mu(x,a)$ is not identified
over $B_a$.
But since $m\leq Y(a) \leq M$
we can bound $\E[Y(a)]$.

Let
${\cal C}(P)$ denote all joint distributions for
$(Y(a): a\in {\cal A})$ and let $X$ and $A$ such that
(i) the induced law for $(X,A,Y)$ under consistency is $P$,
(ii) conditional exchangeability holds and
(iii) the potential outcomes are bounded as in (A3$'$), and
(iv) the conditional means obey (A4).
Starting from any law in $\mathcal C(P)$, replace $Y(a)$ on 
$B_a$ by $m$ or by $M$. This preserves the observed law because
$P(A=a)=0$ mantains conditional exchangeability since the
replacement is determined by $X$, and also preserves (A4) as 
it only changes the mean at a zero-density dose. Hence
\begin{equation}
L(a) \equiv \inf_{\nu\in {\cal C}(P)}\E_\nu [Y(a)] = \psi(a,m),\ \ \ \ \ 
U(a) \equiv \sup_{\nu\in {\cal C}(P)}\E_\nu [Y(a)] = \psi(a,M)
\end{equation}
where
\begin{equation}
\psi(a,c) = \int_{G_a} \mu(x,a)  dP_X(x)+ c P_X(B_a) 
\end{equation}
with $c\in \{m,M\}$.

\bigskip

\section{Plugin Estimation}
\label{section::plugin}

We first consider a plugin estimator.
We will use data splitting.
Let $2n$ denote the sample size.
Using the first half of the data we construct estimates
$\hat\mu(x,a)$, $\hat \pi(a|x)$ and $\hat p(x)$.
We use the second half to estimate $\psi(a,c)$.
It is tempting to use
$\hat\psi(a,c)= n^{-1}\sum_{i=n+1}^{2n} 
[\hat\mu(X_i,a) I(\hat \pi(a|X_i) > 0) + c I(\hat \pi(a|X_i) =0)]$
for $c\in\{m,M\}$
to estimate $L(a)$ and $U(a)$, where
$I(\cdot )$ is the indicator function.
But this does not yield useful estimators since $\pi(a|x)$ 
gets arbitrarily close to 0 on the set $G_a$.
Furthermore, problems are created when $\hat p(x)$ gets close to 0.
Instead, we use the doubly truncated estimator
\begin{equation}
\hat\psi(a,c)=
\frac{1}{n}\sum_{i=n+1}^{2n} \hat\mu(X_i,a) \ind_{\hat G_{a,v,\delta}}(X_i)+
\frac{c}{n}\sum_{i=n+1}^{2n} (1-\ind_{\hat G_{a,v,\delta}}(X_i))
\end{equation}
where $\ind(\cdot)$ also denotes the indicator function and
\begin{equation}
\hat{G}_{a,v,\delta} = \{x:\ \hat \pi(a|x) > v, \hat p(x) > \delta\}
\end{equation}
which estimates
$G_{a,v,\delta} = \{x:\ \pi(a|x) > v, p(x) > \delta\}$.
Note that $v$ and $\delta$ are fixed positive constants.
The truncation
changes the estimand to
\begin{equation}
\psi_{v,\delta}(a,c) = \int[ \mu(x,a) \ind_{G_{a,v,\delta}}(x) + c (1-\ind_{G_{a,v,\delta}}(x))]dP_X(x)
\end{equation}
and we have
$$
\psi_{v,\delta}(a,m) \leq L(a) \leq \psi(a) \leq U(a) \leq \psi_{v,\delta}(a,M)
$$
so this yields valid bounds.
It is tempting to let $v$ and $\delta$ tend to 0
but this creates serious complications.
Indeed, the limiting distribution becomes very
difficult to deal with and may not even be Gaussian.
The indicator functions in the plugin estimator
lead to slow rates.
Furthermore, the asymptotic variance is driven by
the behavior on the set
$\Gamma_v=\{x:\ \pi(a|x) = v\}$
where the propensity can be very small.
In the next section
we consider a different approach
where we smooth the indicator functions.

Recall that
$r(x,a)=\mu(x,a)f(x,a)$
and let
$\Gamma_v=\{x\in {\cal S}_X:\pi(a|x)=v\}$ denote the level set.
Write $K_{X,b}(u)=b^{-d}K_X(u/b)$ and $K_{A,h}(t)=h^{-1}K_A(t/h)$.
Using the first $n$ observations, define
\begin{align*}
\widehat f(x,a)&=n^{-1}\sum_{i=1}^n K_{X,b}(x-X_i)K_{A,h}(a-A_i),\ \ 
\widehat r(x,a)=n^{-1}\sum_{i=1}^n Y_iK_{X,b}(x-X_i)K_{A,h}(a-A_i),\\
\widehat p(x)&=n^{-1}\sum_{i=1}^n K_{X,b}(x-X_i),\qquad
\widehat\pi(a|x)=\begin{cases}\widehat f(x,a)/\widehat p(x),&\widehat p(x)>\delta/4,\\0,&\text{otherwise}.\end{cases}
\end{align*}
For fixed $m'<m<M<M'$, define
$\widehat\mu(x,a)$ as $\widehat r(x,a)/\widehat f(x,a)$ clipped to $[m',M']$
if $\widehat f(x,a)>v \delta/4$, and zero otherwise.
Write $\mu(x)=\mu(x,a)$, $\pi(x)=\pi(a|x)$, and similarly for their estimates.
Let $G_{a,v}=\{x\in {\cal S}_X:\pi(a|x)>v\}$.
Using the second half, define
$$
\widehat\psi=n^{-1}\sum_{i=n+1}^{2n}
[c+(\widehat\mu(X_i,a)-c)\ind_{\hat{G}_{a,v,\delta}(X_i)}]
$$

We make the following assumptions:

(P1) The observations are iid, the support ${\cal S}_{X,A}$ of $(X,A)$ is compact,
$f$ is bounded, and $m < Y < M$ almost surely.

(P2) $p_X(x)$ is bounded and $\inf_{x\in U}p_X(x) > 0$ where $U$ is defined in (P3).

(P3) For some $0<\rho<v/2$, the set $B=\{x\in D:\pi(a|x)\ge v-\rho\}$
is compact and contained in an open set $U$ with $\overline U\subset\operatorname{int}(D)$
and $\overline U\times\{a\}\subset\operatorname{int}({\cal S}_{X,A})$.
Assume that $0 < \delta < \inf_{x\in U}p(x)/4$.
The level set $\Gamma_a$ is nonempty and $\inf_{\Gamma_a}\|\nabla\pi\|>0$.
The functions $f,r$ are $C^s$ 
(i.e. they have $s$ continuous derivatives)
on a neighborhood of $\overline U\times\{a\}$
and $p$ is $C^s$ on a neighborhood of $\overline U$, with bounded derivatives,
where $s>d$ is an integer.

(P4) The kernels $K_X$ and $K_A$ are bounded, compactly supported, of order $s$ 
and bounded
Lipschitz first derivatives. The covariate kernel $K_X$ is radial.
The bandwidths satisfy $b=h =n^{-t}$, where
$(2(s+1))^{-1}  <t< (2(d+1))^{-1}$.

(P5) For some $\epsilon_0>0$, the joint density $f$, extended by zero outside its support, 
is continuous on $\mathbb R^d\times[a-\epsilon_0,a+\epsilon_0]$. The marginal density $p$ is continuous on $\operatorname{int}({\cal S}_X)$.

\begin{theorem}
\label{thm:clt}
Assume (P1)--(P5).
Let $\psi=\psi_{v,\delta}(a,c)$.
Then
$$
\sqrt{nbh}(\widehat\psi-\psi)\ \xrightarrow{d}\ N(0,V_v),
$$
where
$k_\perp(u)=\int_{\mathbb R^{d-1}}K_X(z,u)\,dz$,
$$
V_v=v\|K_A\|_2^2\|k_\perp\|_2^2
\int_{\Gamma_v}\frac{p(z)(\mu(z)-c)^2}{\|\nabla\pi(z)\|^2}\,d\Hh(z)
$$
and ${\cal H}$ denotes Hausdorff measure.
\end{theorem}

The variance term is unusual.
In particular, the variance is dominated
by the behavior on the level set
$\Gamma_a$ where the propensity tends to be small.
The rate is $1/\sqrt{nbh}$ which is slower than
the usual plugin rate $1/\sqrt{nh}$.
In the next section we improve the rate
by smoothing the indicator functions.

The proof is in the appendix.
There are some technical complications but
the basic strategy is simple
and we outline it here to highlight
an important conceptual point.
Let $g = c + (\mu-c)\ind_{G_{a,v,\delta}}$ and
$\hat g = c + (\hat\mu-c)\ind_{\widehat G_{a,v,\delta}}$.
Write
$Pg = \int g(x) dP(x)$
and $P_n g = n^{-1}\sum_{i=n+1}^{2n}g(X_i)$.
Then we can decompose
$\hat\psi-\psi$ as
$$
\hat\psi-\psi=(P_n-P)\hat g+T_1+T_2+T_3,
$$
where
$$
T_1=\int_{G_{a,v,\delta}}(\hat\mu-\mu)\,dP_X,\quad
T_2=\int(\mu-c)(\ind_{\widehat G_{a,v,\delta}}-\ind_{G_{a,v,\delta}})\,dP_X,\quad
T_3=\int(\hat\mu-\mu)(\ind_{\widehat G_{a,v,\delta}}-\ind_{G_{a,v,\delta}})\,dP_X.
$$
The first term
$(P_n-P)\hat g$ is of lower order.
The term $T_1$ is bounded by standard kernel calculations.
The term $T_3$ is a product of two error terms
which makes it negligible.
The dominant term is $T_2$
which measures the error in
estimating the truncation set
$G_{a,v,\delta}$ with
$\hat G_{a,v,\delta}$.
This shows that the uncertainty is
dominated by the problem of finding the region with low
propensity scores.

\section{Smoothed Indicators}
\label{section::smoothed}

An alternative to using the
hard cutoff $I(\pi(a|x) > v)$
is to use a smooth approximation
to the indicator as in
\cite{susmann2025}.
They used smoothed indicators
to make the estimand pathwise differentiable.
Pathwise differentiability
is out of reach for continuous treatments.
But we shall see that it does improve the rate.

Fix $\gamma >0$ and define 
$s(u)=e^{-u/\gamma}$.
Then $s(\pi(a\mid X))$ and $1-s(\pi(a\mid X))$ act as smooth approximations to
$I(\pi(a|X) = 0)$ and $I(\pi(a|X) >0)$.
We also define
$$G(u)=\int_0^{1/\gamma}e^{-tu}\,dt,\qquad
w(u)=uG(u)=1-s(u).
$$
For $u\ne0$, $G(u)=(1-e^{-u/\gamma})/u$, and $G(0)=1/\gamma$.
We shall see that the function $G$ plays an important role
in the analysis.
Specifically, a smoothed effect can be defined by
$$
\int (\mu (1-s) + cs) dP_X = \int  [(r/p) G(f/p) + c s(f/p)] dP_X
$$
The propensity score is absorbed into the function $G$ which is a bounded
continuous function and
this ameliorates the effect of $\pi(a|x)$ being 0.
Unfortunately,
this smoothing operation is not
sufficient to yield a central limit theorem.
The reason is that the marginal density $p_X(x)$ can be 0 at the boundary
of its support and
this makes the partial derivatives of $G$ unstable.
The solution is to introduce 
a second layer of smoothing.
Let
$t:\R\to[0,1]$ be a smooth function such that $t(z)=0$ for $z\le1$ and $t(z)=1$ for $z\ge2$.
For example
$t(z) = \Omega(z-1)/(\Omega(z-1) + \Omega(2-z))$
where
$\Omega(u)=e^{-1/u}$ for $u>0$ and $\Omega(u)=0$ for $u\le0$.
Let
$T_\delta(p)=t(p/\delta)$ and define
\begin{equation}\label{eq:F}
F_\delta(r,f,p)=c+T_\delta(p)\left\{\frac rp G(f/p)+c\,\big[s(f/p)-1\big]\right\}
\end{equation}
where we recall that $r(x,a) = \mu(x,a)f(x,a)$, $c\in\{m,M\}$,
$f(x,a)$ is the joint density of $(X,A)$ and $p(x) = p_X(x)$ is 
the density of $X$. 
The smoothing for $p$ is slightly different than the smoothing 
for $\pi$. This keeps the first and second derivatives bounded 
on compact sets as $p(x)\to 0$.
Thus $F_\delta$ has a uniform Taylor approximation on compact sets
as both $\pi$ and $p$ approach 0.
Another choice that works is
$T_\delta(u)=e^{-\delta/(u-\delta)}$ for $u>\delta$, and zero otherwise.

Then we define
\begin{equation}\label{eq:target}
\psi_{\gamma,\delta}(a,c)=
\E\left[c+T_\delta(p(X))\{\mu(X,a)-c\}\{1-s(\pi(a\mid X))\}\right]=
\int F_\delta\big(r(x,a),f(x,a),p(x)\big)p(x)\,dx.
\end{equation}.
It is straightforward to check that
$$
\psi_{\gamma,\delta}(a,m) \leq L(a) \leq \psi(a) \leq U(a) \leq \psi_{\gamma,\delta}(a,M)
$$
and that
$\lim_{\gamma \to 0,\delta \to 0}\psi_{\gamma,\delta}(a,c) \to \psi(a,c)$.
For estimates $\widehat r,\widehat f,\widehat p$ based on the first $n$ observations, define
the doubly smoothed estimate
\begin{equation}\label{eq:est:double}
\widehat\psi_{\gamma,\delta}(a,c)=\frac1n\sum_{i=n+1}^{2n}
F_\delta\big(\widehat r(X_i,a),\widehat f(X_i,a),\widehat p(X_i)\big).
\end{equation}

Note that we estimate
$r(x,a)$ and $f(x,a)$ separately
and then take
$\hat\mu(x,a) = \hat r(x,a)/\hat f(x,a)$
rather than estimating
$\mu(x,a)$ directly with a local polynomial estimator.
The reason is that, if we used a 
local polynomial estimator,
then we need to show a valid linearization of this
estimator to get a central limit theorem.
The usual proofs for this linearization can fail since $\pi(a|x)$
can be zero (or close to 0) in our setting.

Recall that $K_X:\R^d\to\R$ and $K_A:\R\to\R$ are bounded, 
compactly supported, order-$k$ kernels, each integrating to one, 
and let $K_P:\R^d\to\R$ be another such kernel.
Assume these kernels are Lipschitz.
Put
$K_{X,b}(z) = b^{-d} K_X(z/b)$, \quad
$K_{P,b}(z) = b^{-d} K_P(z/b)$, \quad
$K_{A,h}(z) = h^{-1} K_A(z/h)$  \quad
and
\begin{align*}
\widehat f(x,a)&=\frac1n\sum_{i=1}^n K_{X,b}(x-X_i)K_{A,h}(a-A_i),\quad
\widehat r(x,a)=\frac1n\sum_{i=1}^n Y_iK_{X,b}(x-X_i)K_{A,h}(a-A_i),\\
\widehat p(x)&=\frac1n\sum_{i=1}^n K_{P,b}(x-X_i).
\end{align*}
Define
\begin{equation}
\Lambda_a(x,y)=G(\pi(a\mid x))(y-\mu(x,a))  +\frac{\mu(x,a)-c}{\gamma}s(\pi(a\mid x))
\end{equation}

\begin{theorem}
\label{thm:double}
Assume the following.
\begin{enumerate}
\item[(i)] $X$ has compact support $D\subset\R^d$; $p$ is bounded, nonnegative, and may vanish on $\partial D$. 
$Y$ is bounded as $m < Y < M$.
Also, $f(x,a),r(x,a)$ are bounded. (There is no lower bound on $p$.)
\item[(ii)] For some integer $k>d$, the functions $p(x)$ and $(x,t)\mapsto f(x,t),r(x,t)$ have globally bounded $C^k$ derivatives on $\R^d$ and $\R^{d+1}$, respectively, with derivatives of order $k$ uniformly continuous. 
The kernels have order $k$. 
(These are \emph{global} regularity conditions on the densities extended by zero outside their supports.)
\item[(iii)] The bandwidths satisfy
$$
 b\asymp n^{-1/(2k+d)},\qquad h=n^{-q},\qquad
 \max\left\{\frac{d}{2k+d},\frac1{2k+1}\right\}<q<\frac{2k-d}{2k+d}.
$$
\item[(iv)] The function
$\Lambda_a(x,y)$ is continuous in the sense that
$$
 \int \E[\Lambda_a(X,Y)^2\mid X=x,A=t]f(x,t)\,dx
 \longrightarrow
 \int \E[\Lambda_a(X,Y)^2\mid X=x,A=a]f(x,a)\,dx
$$
as $t\to a$
and similarly for
$T_\delta(p)\Lambda_a$.
The limit variance $V_{\gamma,\delta}$ defined below is positive. 
\end{enumerate}
Then
$$
\sqrt{nh}\big\{\widehat\psi_{\gamma,\delta}(a,c)-\psi_{\gamma,\delta}(a,c)\big\}
\ \Longrightarrow\ N\big(0,V_{\gamma,\delta}(a)\big),
$$
where
\begin{equation}\label{eq:variance:double}
V_{\gamma,\delta}(a)=R_A\int T_\delta(p(x))^2
\E[\Lambda_a(X,Y)^2\mid X=x,A=a]f(x,a)\,dx
\end{equation}
and $R_A=\int K_A(v)^2\,dv$.
\end{theorem}

A density estimator can be based on local polynomial estimation
similar to the construction in \cite{bertin2019}.
First consider estimating the density $p(x)$ of $X$.
Let $\ell \geq 0$ and
let
$m(z)$
denote the set of monomials
$z^\alpha$
for $\alpha = (\alpha_1, \ldots, \alpha_d)$
with $\sum_j \alpha_j \leq \ell$.
We assume that the $m(z)$
is arranged in a vector and that
the first element of $m(z)$ is 1.
Let $e_0 = (1,0,\ldots, 0)$.
Let
$$
Q_x(\theta)=\int_{{\cal S}_X} K\left(\frac{x-u}{h}\right)
\left[ p(u) - m\left(\frac{x-u}{h}\right)^T \theta\right]^2 du =
h^d \theta^T S(x,h) \theta - 2h^d \theta^T v(x,h) + c_0
$$
where
\begin{align*}
S(x,h) &= \int K(z)m(z) m(z)^T I(x -hz\in {\cal S}_X) dz\\
v(x,h) &= h^{-d}\int_{{\cal S}_X} K\left(\frac{x-u}{h}\right)m\left(\frac{x-u}{h}\right) p(u)du
\end{align*}
and $c_0$ is a constant.
This is minimized by
$\theta(x) = S^{-1}(x,h)v(x,h)$.
We define
$$
\hat\theta(x) = S^{-1}(x,h)\hat v(x,h)
$$
where
$$
\hat v(x,h) = \frac{1}{n h^d}\sum_i K\left(\frac{x-X_i}{h}\right)m\left(\frac{x-X_i}{h}\right).
$$
The estimator of $p(x)$ is
$\hat p(x) = e_0^T \hat\theta(x)$.
We can then write
$$
\hat p(x) = \frac{1}{n h^d}\sum_i L_{x,h}\left( \frac{x-X_i}{h}\right)
$$
where
$$
L_{x,h}(z) = K(z) e_0^T S^{-1}(x,h)m(z)I(x-hz \in {\cal S}_X).
$$
If the support is known, the kernel is nonnegative, and
$\inf_{x\in{\cal S}_X}\lambda_{\min}(S(x,h))$ is bounded away from
zero for small $h$, the usual calculations give, for a
$\beta$-H\"older density and a sufficiently high polynomial order, bias $O(h^\beta)$, and variance $O(1/(nh^d))$.
The estimator is linear and adapts to the boundary. Theorem 2 uses the product-kernel estimators above.
See 
\cite{bertin2019}
for more details.
Similar constructions yield
estimates of $p(x,a)$ and $r(x,a)$.

\bigskip

\section{A Semiparametric Approach}
\label{section::semi}

The most difficult part of estimating the bounds
is locating the sets $G_a$ and $B_a$ or, equivalently,
estimating the support ${\cal S}_{X,A}$.
Using a parametric model for $\pi(a|x)$ is not useful
since most parametric model have full support.
In this section we introduce a semiparametric method
for estimating the support
which does not require estimating the propensity.

Let $W = (X,A)$ and assume
\begin{equation}
W_i = \theta + \Lambda^{1/2} Z_i
\end{equation}
where $\theta\in\mathbb{R}^{d+1}$,
$\Lambda$ is a $(d+1)\times(d+1)$ positive definite matrix
and $Z_i$ is rotationally symmetric with
support $\{z\in\mathbb{R}^{d+1}:\ ||z||\leq 1\}$.
This implies that
the support $G$ of $P_W$ is an ellipse.
We can write
$Z = R U$ where $U$ is uniform on the sphere and $R$
is a random radius in $[0,1]$ with
$U$ independent of $R$.
Let $\Sigma$ denote the covariance of $W$ and
note that $\Sigma = c_0 \Lambda$ for some $c_0$.
The support of $(X,A)$ is
$$
{\cal S}_W \equiv {\cal S}_{X,A} = \Bigl\{ w:\ (w-\theta)^T \Lambda^{-1} (w-\theta) \leq 1\Bigr\}
$$
where $\theta = \E[W]$.

Now we estimate the support.
Let
$$
\hat{\cal S}_W = \{ w:\ (w-\overline{W})^T \hat\Sigma^{-1}  (w-\overline{W})\leq \xi\} =
\{ w:\ (w-\overline{W})^T \hat \Lambda^{-1}  (w-\overline{W})\leq 1\} 
$$
where
$\overline{W} = n^{-1}\sum_i W_i$,
$\hat\Sigma$ is the covariance,
$\xi$ is the smallest number such that
$\hat{\cal S}_W$ contains all the $W_i$,
$\hat \Lambda = \hat\Sigma/\hat c_0$ and
$\hat c_0 = 1/(\max_i (W_i - \overline{W})^T \hat\Sigma^{-1} 
           (W_i - \overline{W}))$.
We'll see that
$H(\hat {\cal S}_W,{\cal S}_W)=O_P(n^{-1/2})$
where $H$ denotes the
Hausdorff distance:
\begin{equation}
H(C,D) = \inf\Bigl\{\epsilon: \ C \subset D_\epsilon\ \mathrm{and}\ D \subset C_\epsilon\Bigr\}
\end{equation}
where
where $A_\epsilon = \bigcup_{x\in A}B(x,\epsilon)$
and $B(x,\epsilon)$ is a ball of radius $\epsilon$ centered at $x$.
(The proof is contained in the proof of the theorem below.)

{\bf Remark:}
{\em An alternative is to take
$\hat{\cal S}_W$ to be the smallest ellipsoid
containing the data.
Generally, this estimator has a slow rate 
$O(n^{-2/(d+1)})$
(see \cite{polonik1995}).
But in this particular model,
it can be shown that
$H(\hat {\cal S}_W,{\cal S}_W)=O_P(\sqrt{\log n/n})$.
However the proof of this is rather involved so we do not pursue it here
as the estimator above is sufficient for our purposes.}

Let
$D_\eta(w)=1-(w-\theta)^T \Lambda^{-1}(w-\theta),$
and
$\eta=(\theta,\Lambda)$
so that
$\mathcal S_W=\{w:D_\eta(w)\ge 0\}$.
Let 
$\sigma^2(x,a)=\operatorname{Var}(Y\mid X=x,A=a)$.
Let $\omega:\mathbb R\to[0,1]$ 
be a smooth function such that
$\omega(u)=0$ when $u\le 1$
and $\omega(u)=1$ when $u \geq 2$.
For a fixed $\tau>0$, define
$$
q_\tau(x;\eta)=\omega\!\left(\frac{D_\eta(x,a)}{\tau}\right),\qquad
\psi_\tau(a,c)=\E\big[c+\{\mu(X,a)-c\}q_\tau(X;\eta)\big].
$$
This is analagous to the indicator smoothing
in the previous section.
As before we use data splitting
and define
\begin{equation}\label{eq:est:semi}
\widehat\psi_\tau(a,c)=\frac{1}{n}\sum_{i=n+1}^{2n}
\left[c+\{\widehat\mu(X_i,a)-c\}q_\tau(X_i;\widehat\eta)\right].
\end{equation}

The training half is used for $\widehat\eta$ and the product-kernel
estimators $\widehat r,\widehat f$. Take $\widehat\mu=\widehat r/\widehat f$
when $\widehat f>1/\log(n+2)$, clipped to a fixed interval strictly
containing $[m,M]$, and zero elsewhere.
As before, take
$\hat\mu(x,a) = \hat r(x,a)/\hat f(x,a)$
as defined in the previous section.

\begin{theorem}\label{thm:semi}
Fix $a,c$ and $\tau>0$. Assume the elliptical model above with $\Lambda$ positive
definite. Let $C_\tau=\{x:D_\eta(x,a)\ge\tau\}$ be nonempty.
Assume $f$ is positive and $f,r$ are $C^s$ with bounded derivatives
on a neighborhood of $C_\tau\times\{a\}$ whose closure lies in
the interior of the joint support. Assume $p_X$ is continuous near
$C_\tau$, and $Y$ is bounded between $m$ and $M$. Use bounded,
compactly supported Lipschitz kernels of order $s$ that integrate
to one. Put $L=q_\tau p_X/f$ on $C_\tau$ and zero elsewhere, and
assume the map
\[
t\longmapsto\int L(x)^2\E[(Y-\mu(x,a))^2\mid X=x,A=t]f(x,t)\,dx
\]
is continuous at $a$.
Suppose that
\begin{equation}\label{eq:rates}
nh\to\infty,\qquad
\frac{nb^dh}{\log n}\to\infty,\qquad
\sqrt{nh}(b^s+h^s)\to0,\qquad
\frac{\sqrt{nh}\log n}{nb^dh}\to 0
\end{equation}
and that the variance $V_\tau$ defined below is positive.
Also assume that
$P(R>1-\epsilon)\geq c_R\epsilon^2$ for some $c_R>0$ and all sufficiently small $\epsilon>0$.
Then
$H(\hat {\cal S}_W,{\cal S}_W)=O_P(n^{-1/2})$ and
$$
\sqrt{nh}\{\widehat\psi_\tau(a,c)-\psi_\tau(a,c)\} \rightsquigarrow
N(0,V_\tau),
$$
where
\begin{equation}\label{eq:variance:semi}
V_\tau=\|K_A\|_2^2\int_{C_\tau}
\frac{q_\tau(x;\eta)^2\sigma^2(x,a)}{\pi(a\mid x)}p_X(x)\,dx.
\end{equation}
\end{theorem}

\section{Examples}
\label{section::examples}

\begin{figure}[h]
\begin{center}
\begin{tabular}{cc}
\includegraphics[scale=.3]{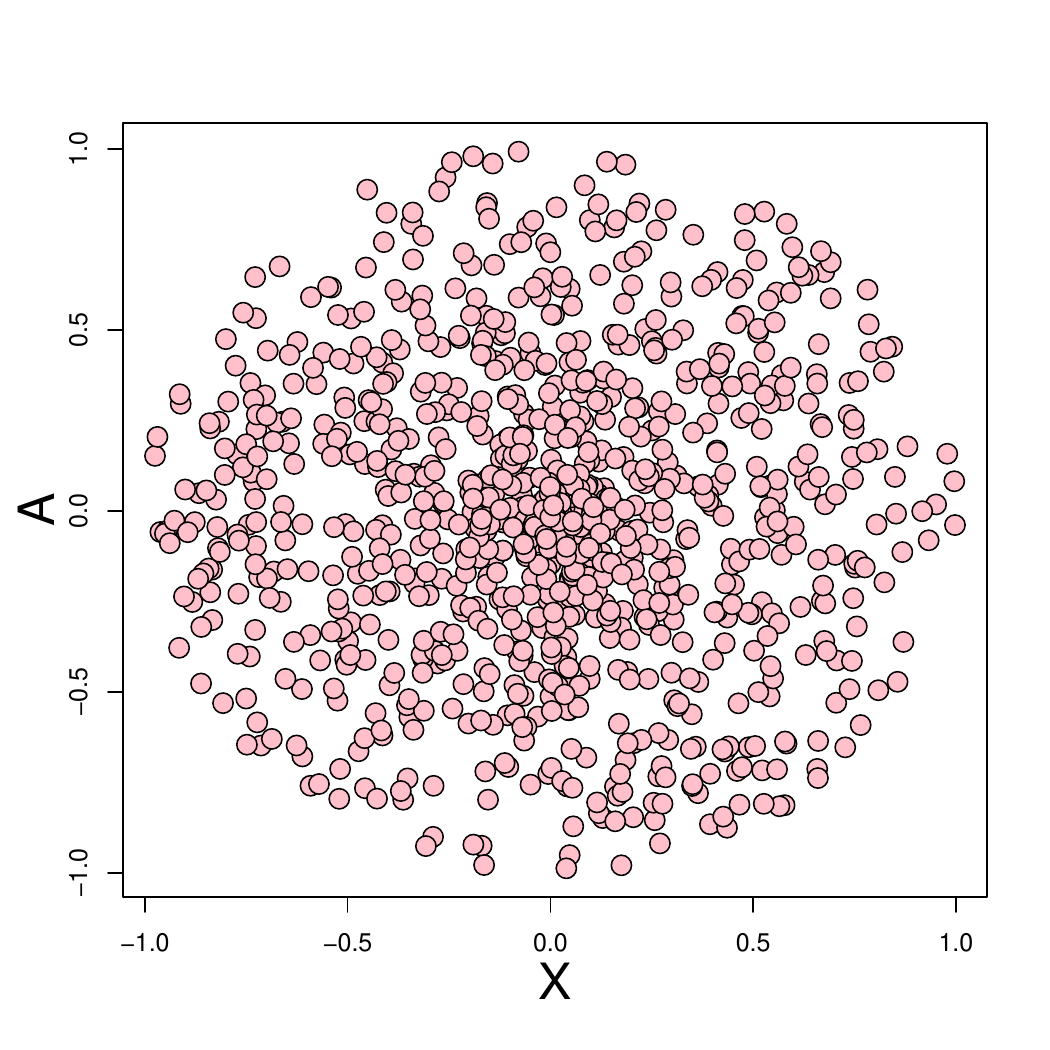} &
\includegraphics[scale=.3]{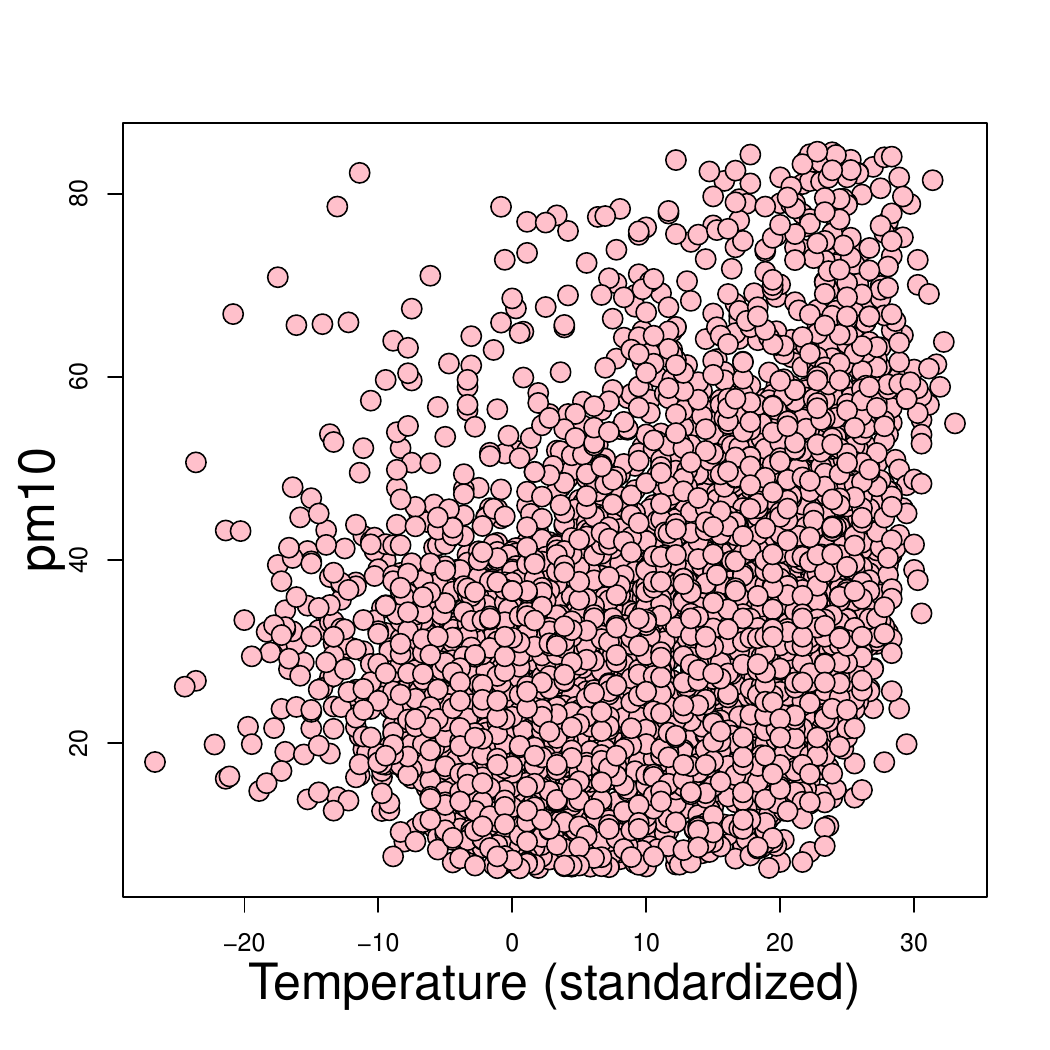}
\end{tabular}
\end{center}
\caption{\em
Left: The synthetic data. Right: pm10 versus temperature for 
the pollution data.}
\label{fig::data}
\end{figure}

We considered a simulated example and data from a pollution study. 
Both data set are in Figure \ref{fig::data}. The simulated example, 
on the left, has support in the unit ball, radius $R$ Uniform on 
$[0,1]$, $X_i = R_i \cos(\theta_i)$, $A_i = R_i \sin(\theta_i)$, 
and $\theta_i$ Uniform on $[0,2\pi]$.

We take $Y_i = .25 + .5 A^2 + \epsilon_i$, $\epsilon_i \sim N(0,.05^2)$,
and set $m=0$ and $M=1$. (Technically, $\epsilon_i$ should be 
truncated but this has little effect.) 
We used kernel estimators with bandwidths chosen by cross-validation,
that gave us $v_n = 1/\sqrt{n h_n}$.

The simulated example consists of 1000 observations
with support in the unit ball, with radius $R$ uniform
on $[0,1]$ where $X_i = R_i \cos(\theta_i)$ and
$A_i = R_i \sin(\theta_i)$, $\theta_i$ is Uniform on 
$[0,2\pi]$ and $R_i$ is Uniform on $[0,1]$.

\begin{figure}[h]
\begin{center}
\begin{tabular}{ccc}
\includegraphics[scale=.18]{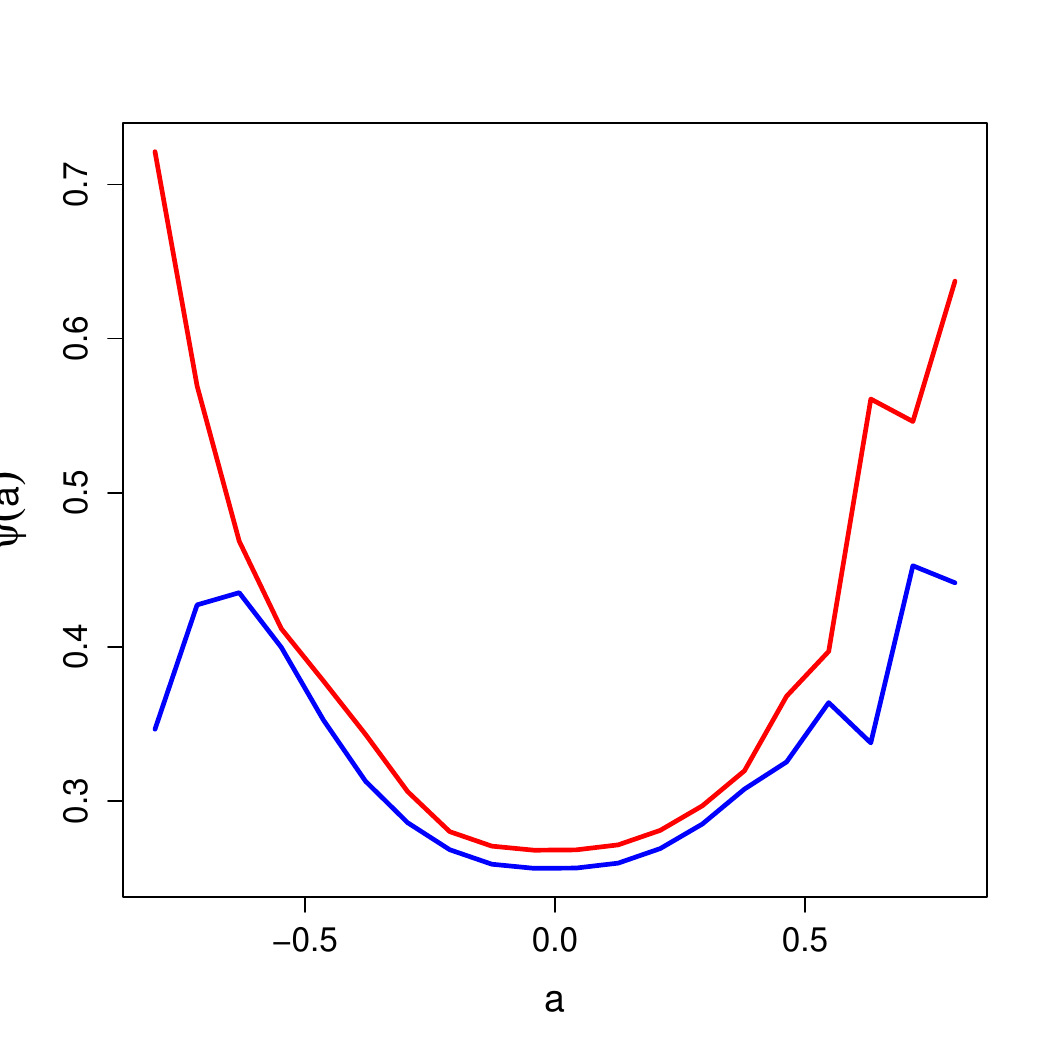} &
\includegraphics[scale=.18]{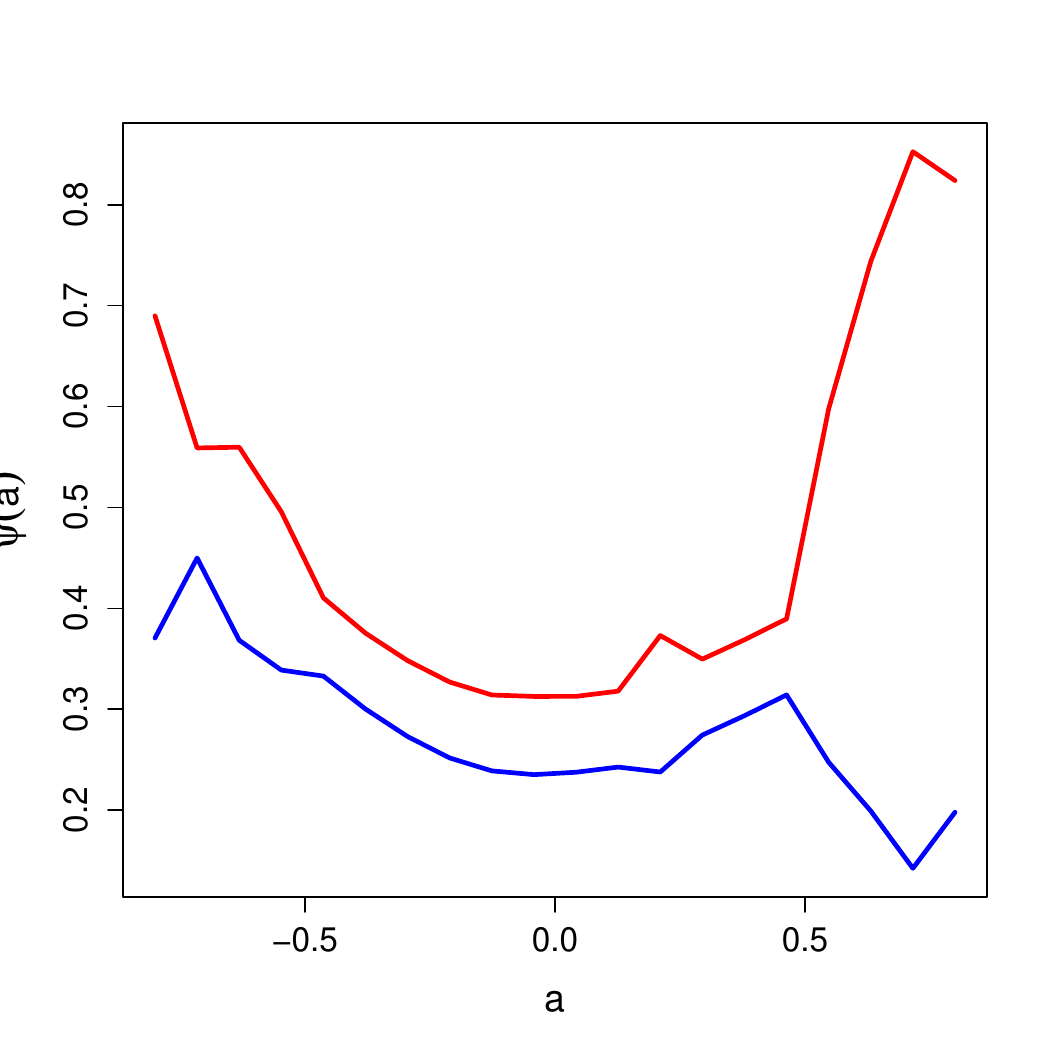} &
\includegraphics[scale=.18]{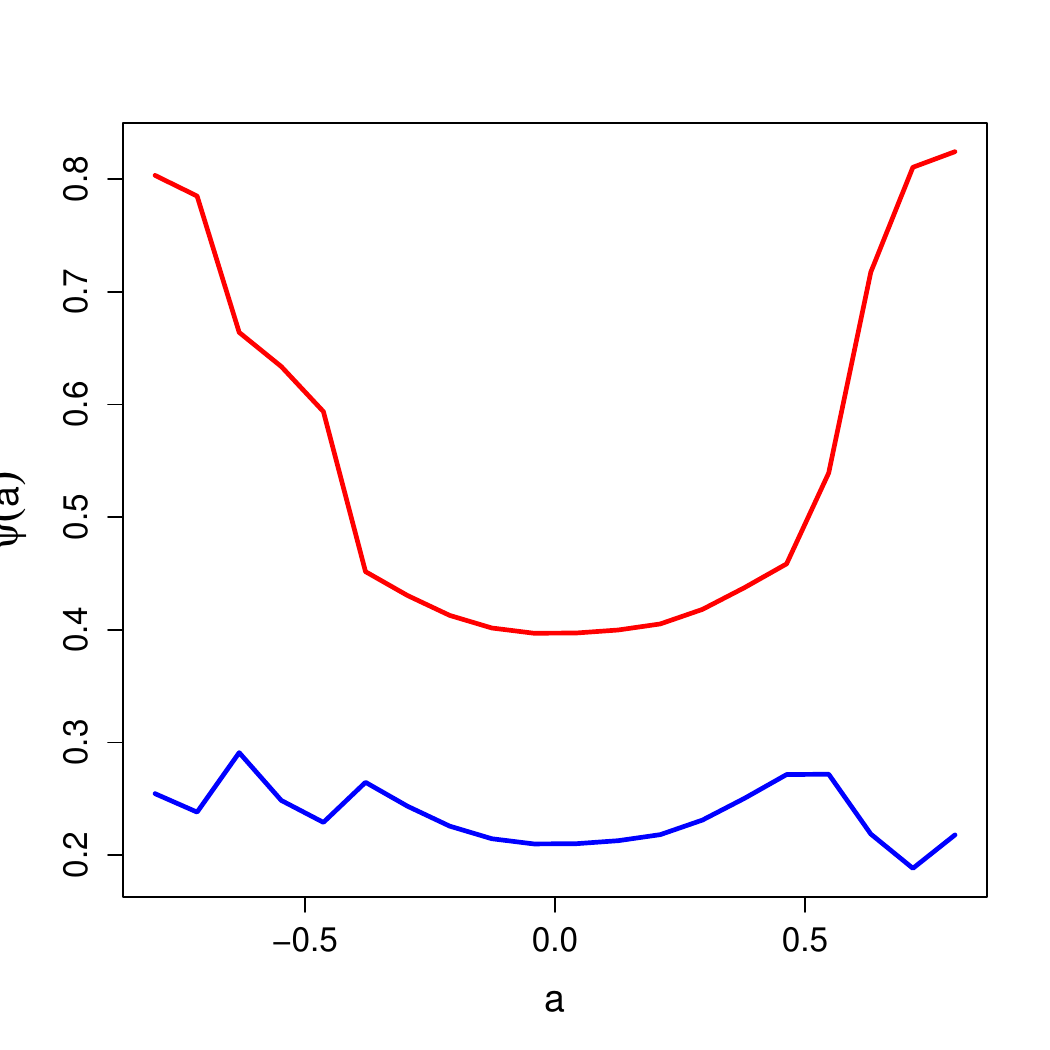} \\
\includegraphics[scale=.18]{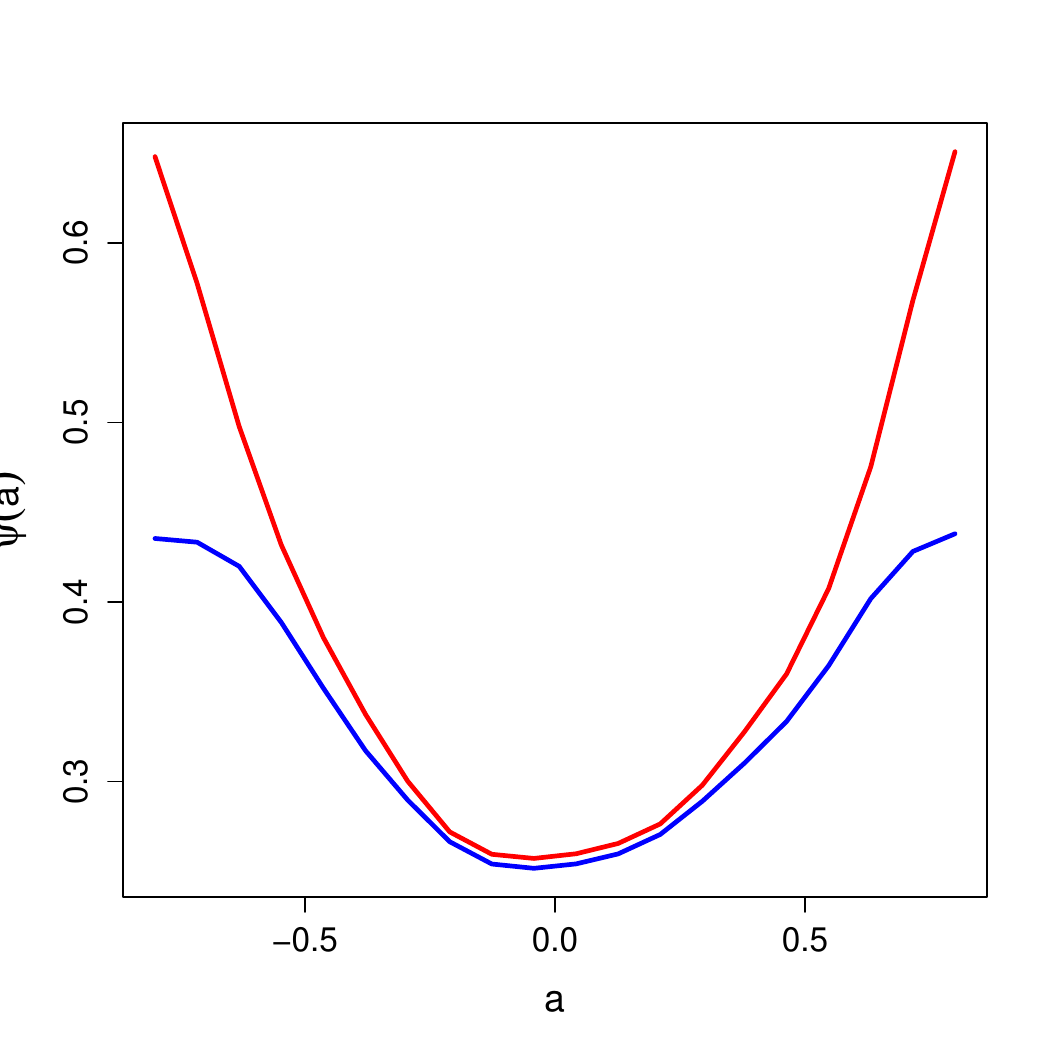} &
\includegraphics[scale=.18]{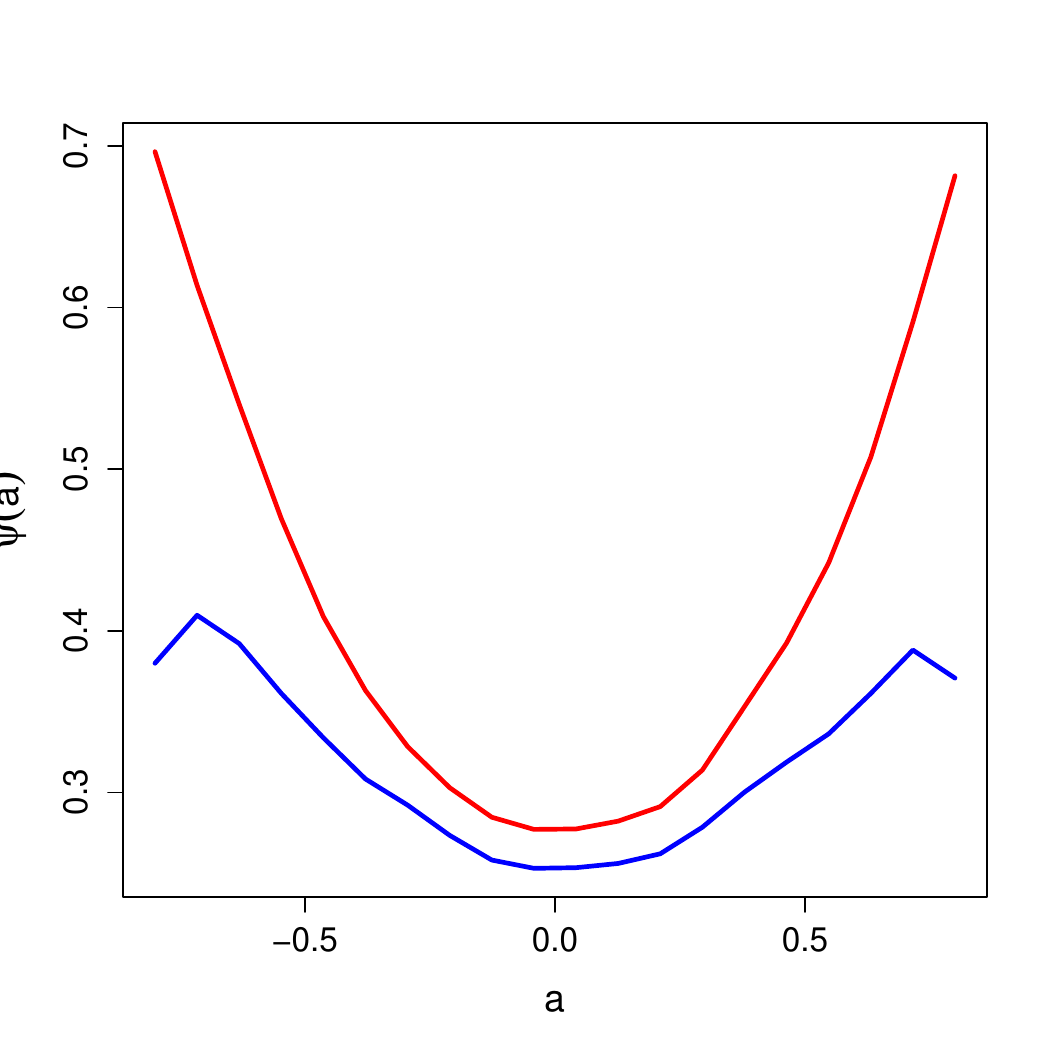} &
\includegraphics[scale=.18]{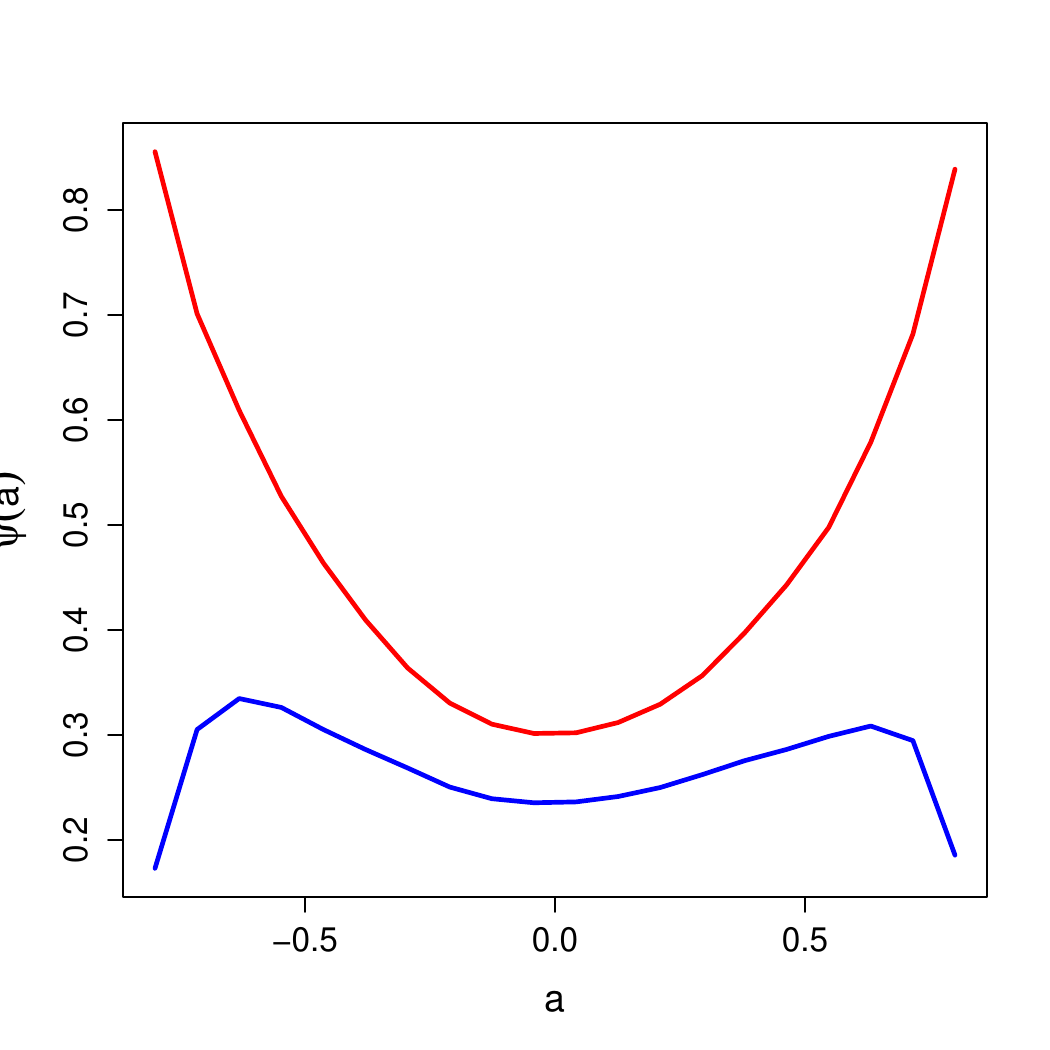} \\
\includegraphics[scale=.18]{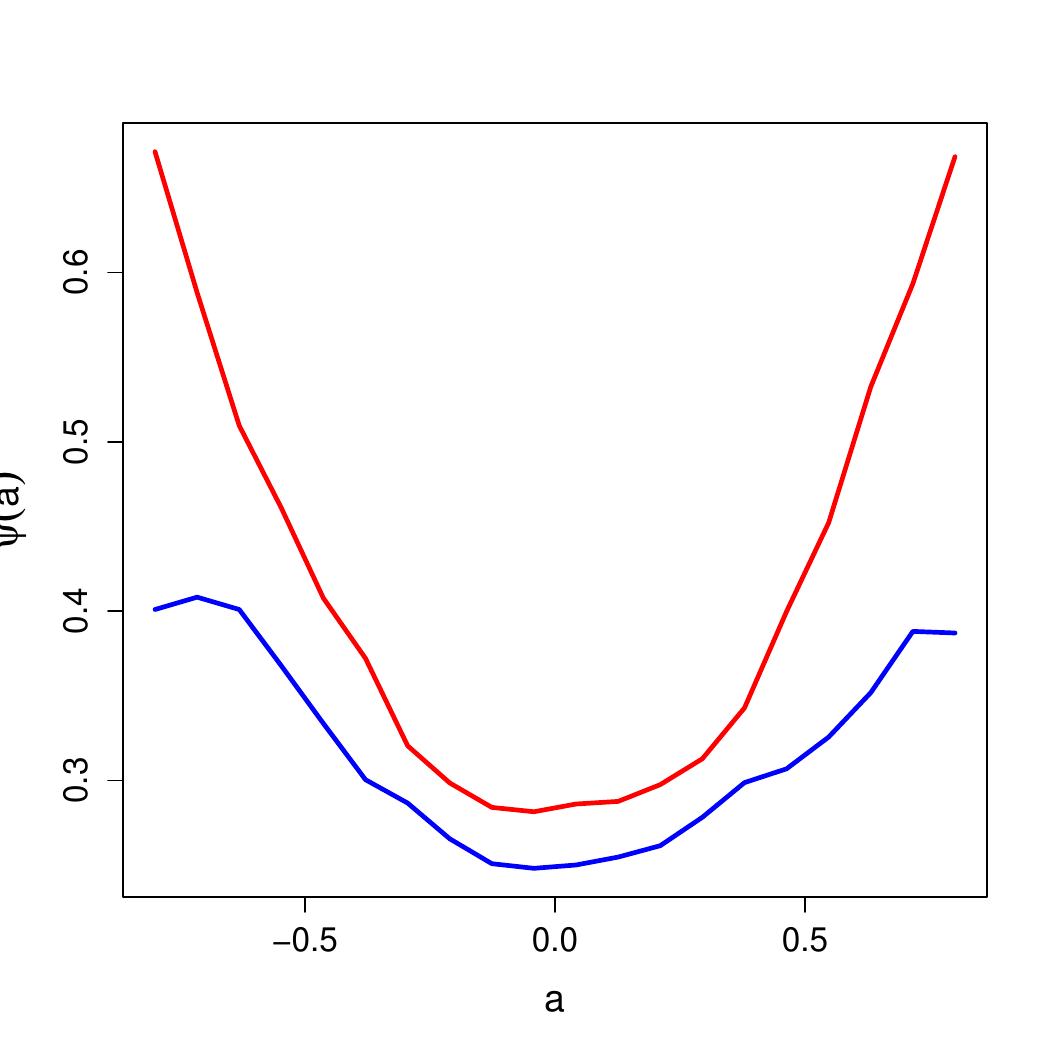} &
\includegraphics[scale=.18]{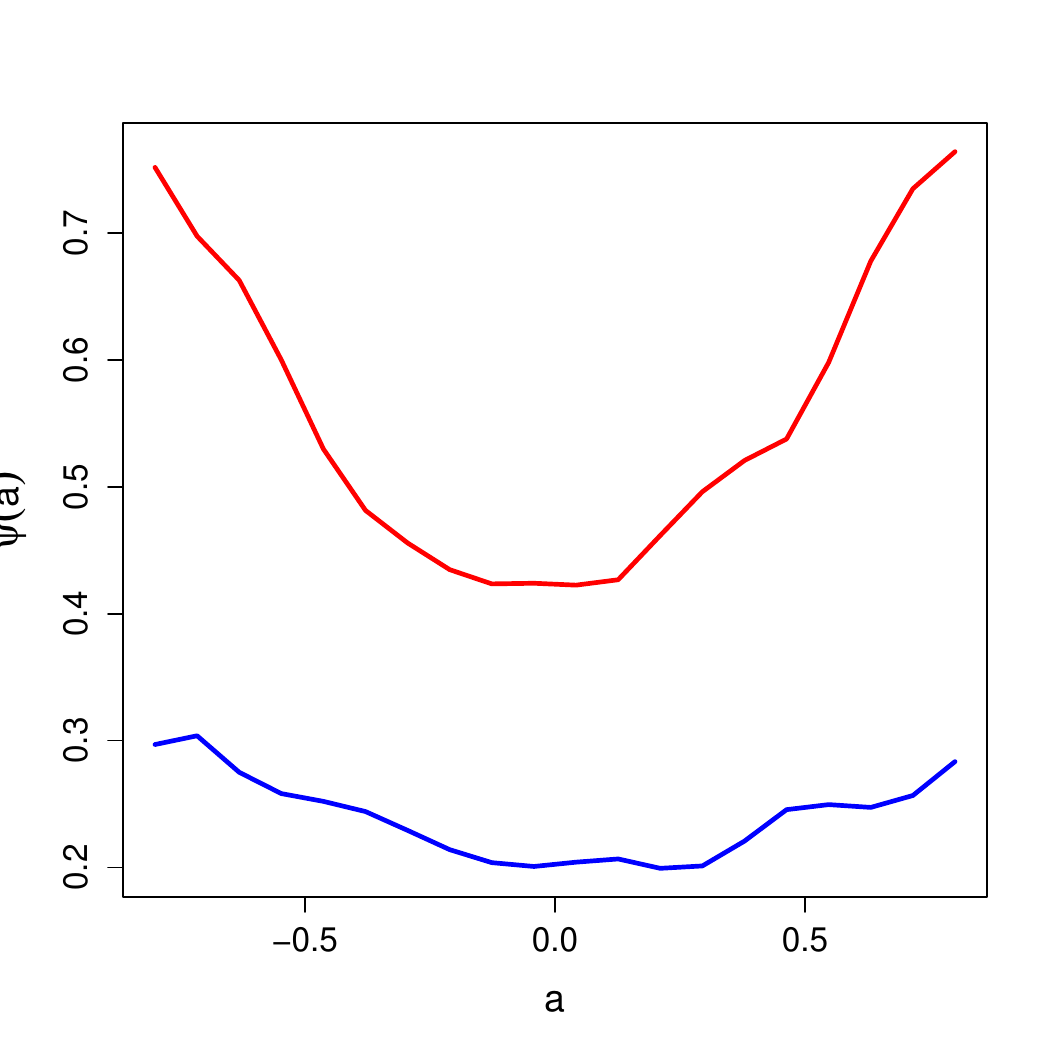} &
\includegraphics[scale=.18]{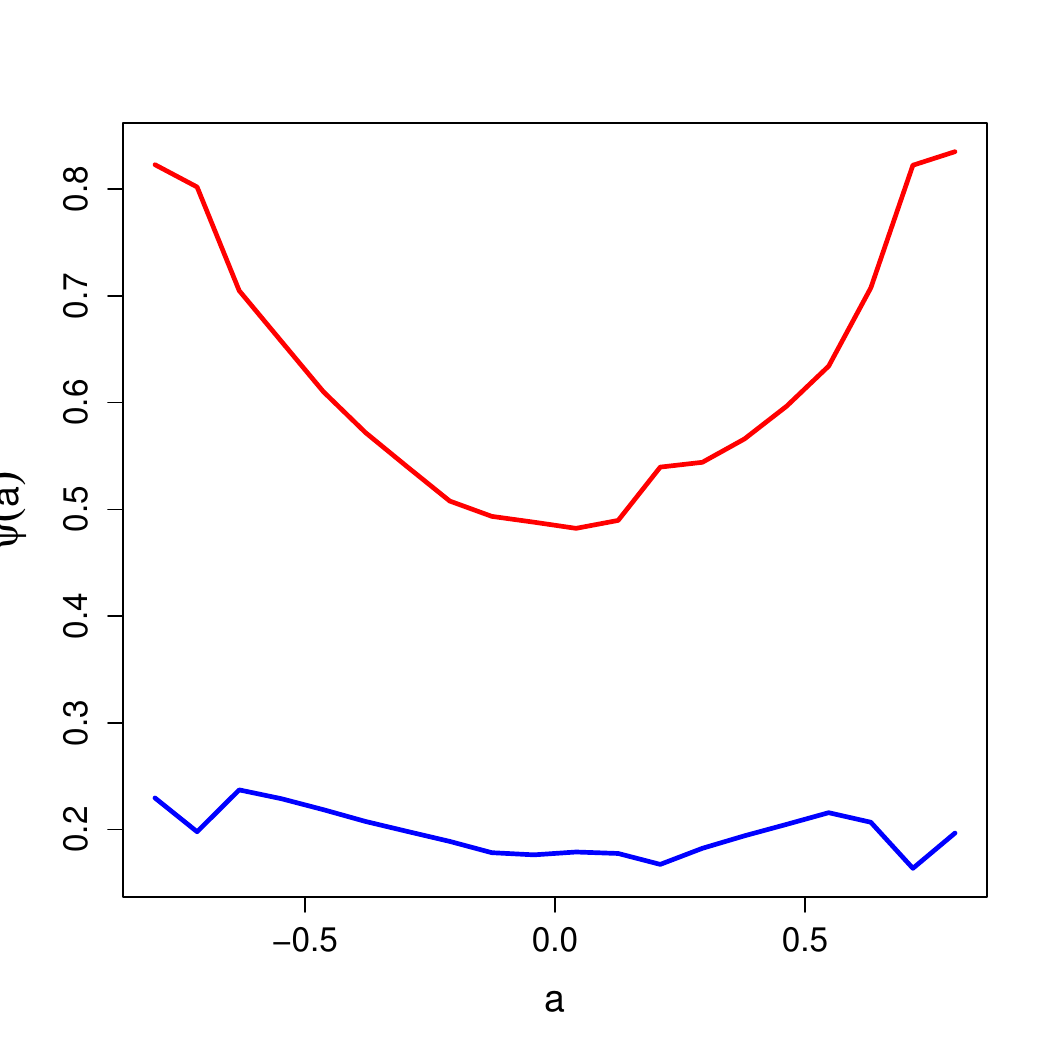} \\
\end{tabular}
\end{center}
\caption{\em Simulated example. First row: Plugin. 
Second row: Semiparametric. Third row: Smoothed.
The three columns correspond to increasing large truncation constants.}
\label{fig::synthetic}
\end{figure}

Figure \ref{fig::synthetic} show the lower .90 confidence 
interval on the lower bound $L(a)$ and the upper .90 confidence 
interval on the upper bound $U(a)$. (These are pointwise bounds; 
uniform bands can be obtained by the bootstrap). 
As expected, the bounds are wide near the endpoints corresponding to
the regions where positivity is violated.
We used three different choices of the truncation parameters
corresponding to quantiles of the relevant functions.
Specifically, we took the .01, .05 and .10 quantiles of the estimated function being
truncated
The three columns of plots correspond to increasing the truncation
parameters which naturally lead to wider bounds.
As a practical matter, we recommend using the .01 quantile
which seems to work well in practice.

\bigskip

The pollution data, available in the R package {\em dlnm},
contain daily mortality, weather, and pollution measurements 
(pm10) for Chicago from 1987 through 2000 from the 
National Morbidity, Mortality and Air Pollution Study 
(NMMAPS).  The outcome is $Y = I(D_t > q_{.75})$, where $D_t$ is 
the daily all-cause death count and $q_{.75}$ is the 
75th quantile of $D_t$. The exposure is pm10, a measure of 
pollution. The confounders are temperature, dew point, time, 
$\sin(2\pi d_t/365), \cos(2\pi d_t/365), \sin(4\pi d_t/365),
\cos(4\pi d_t/365)$, where $d_t$ is day of the year.
The Fourier terms are to capture seasonal effects.
The right plot of Figure \ref{fig::data} shows temperature versus 
pm10, where we see the possibility of low density regions.

To explore the sensitivity to the truncation parameters
we report results for several choices.
For $\delta$ we use the .01, .05, .10 quantiles
of the estimated density of $p_X(x)$.
We do the same for $v$ and $\gamma$
using quantiles of the estimate of $\pi(a|x)$.
In the semiparametric model, we use quantiles 
of the distance of the data from the boundary of the ellipse.

There appears to be little effect of pollution on mortality.
But notice that the bounds get quite wide for higher pollution 
levels. This is because of the sparsity of the data in that region.
But this is precisely where we might expect the largest effect.
So this analysis should not be interpreted to mean that
there is no causal effect.
Rather, it suggests that a lack of positivity makes
the causal effect very uncertain.

\begin{figure}[h]
\begin{center}
\begin{tabular}{ccc}
\includegraphics[scale=.18]{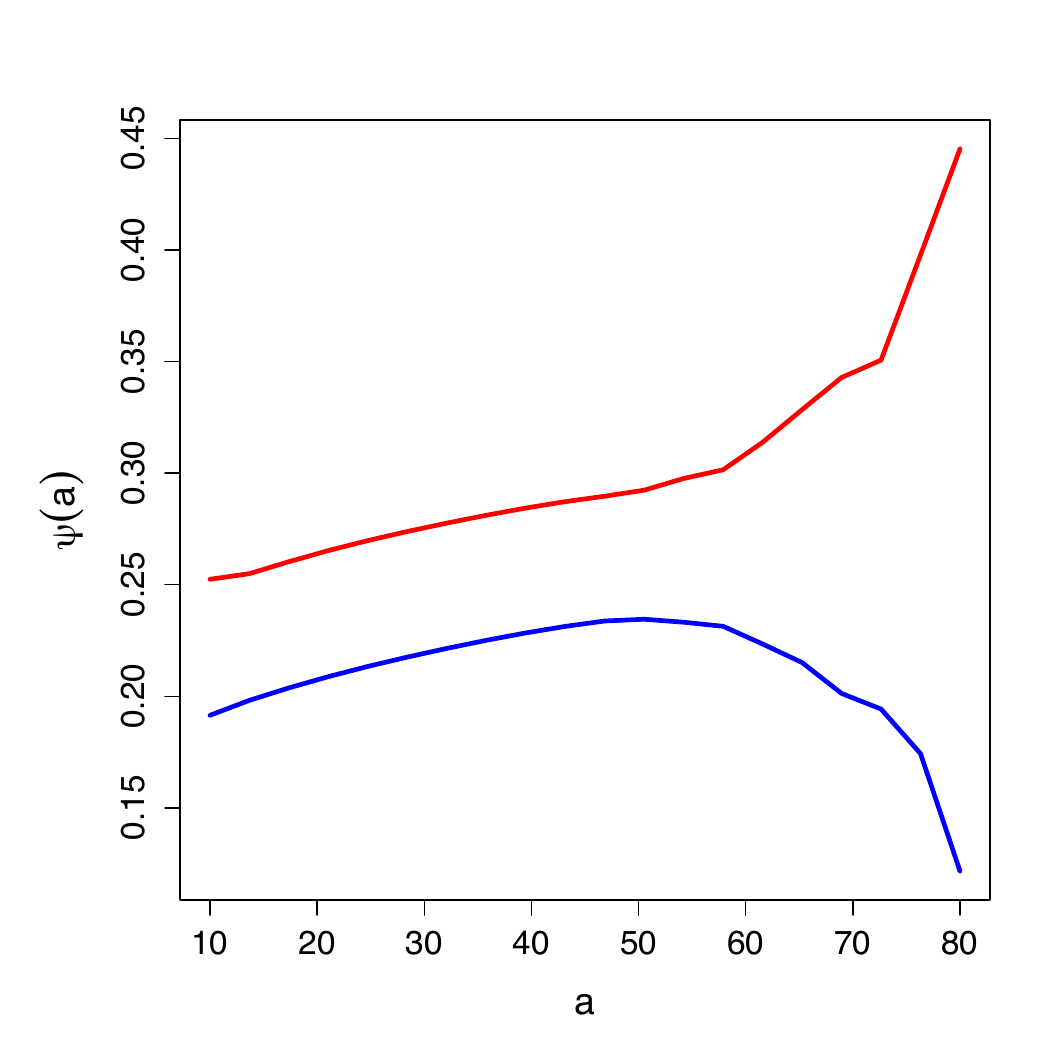} &
\includegraphics[scale=.18]{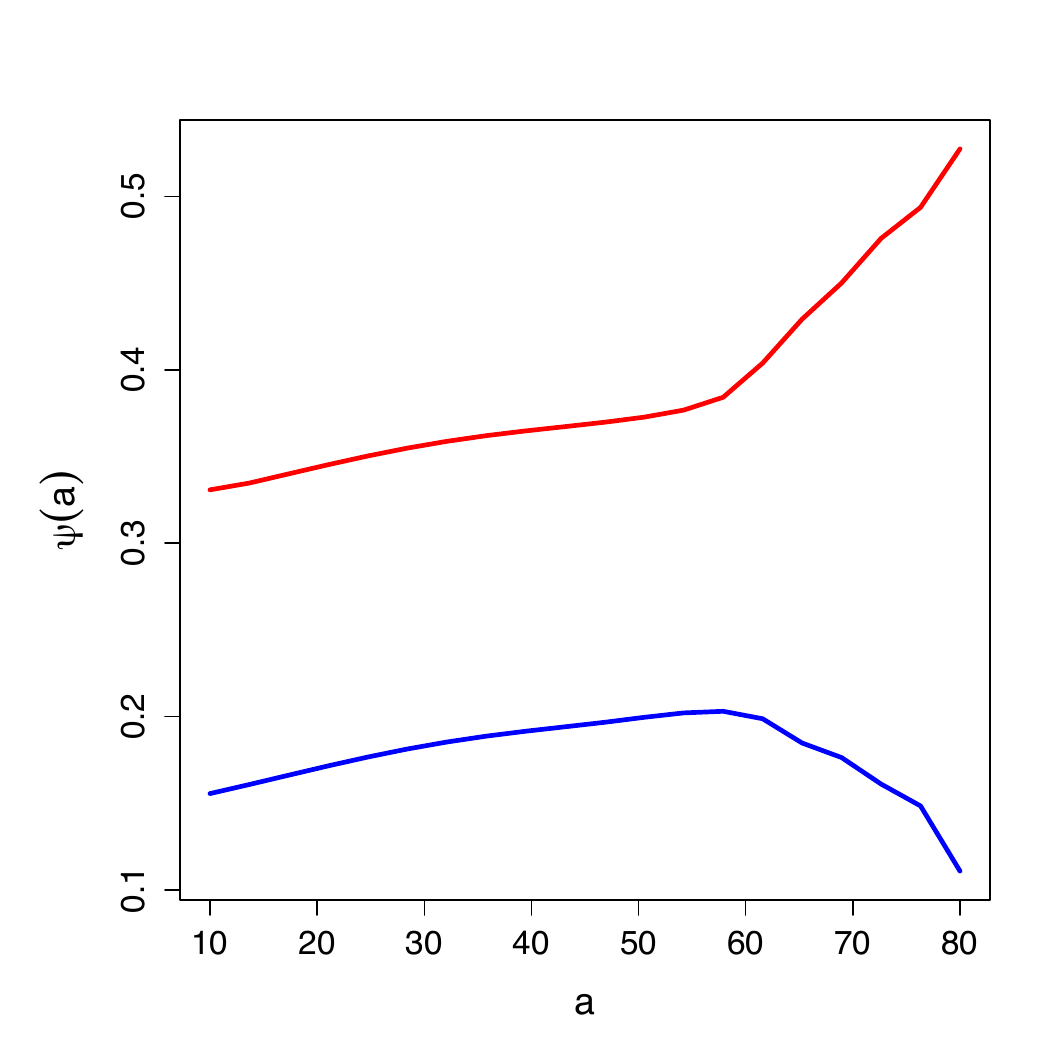} &
\includegraphics[scale=.18]{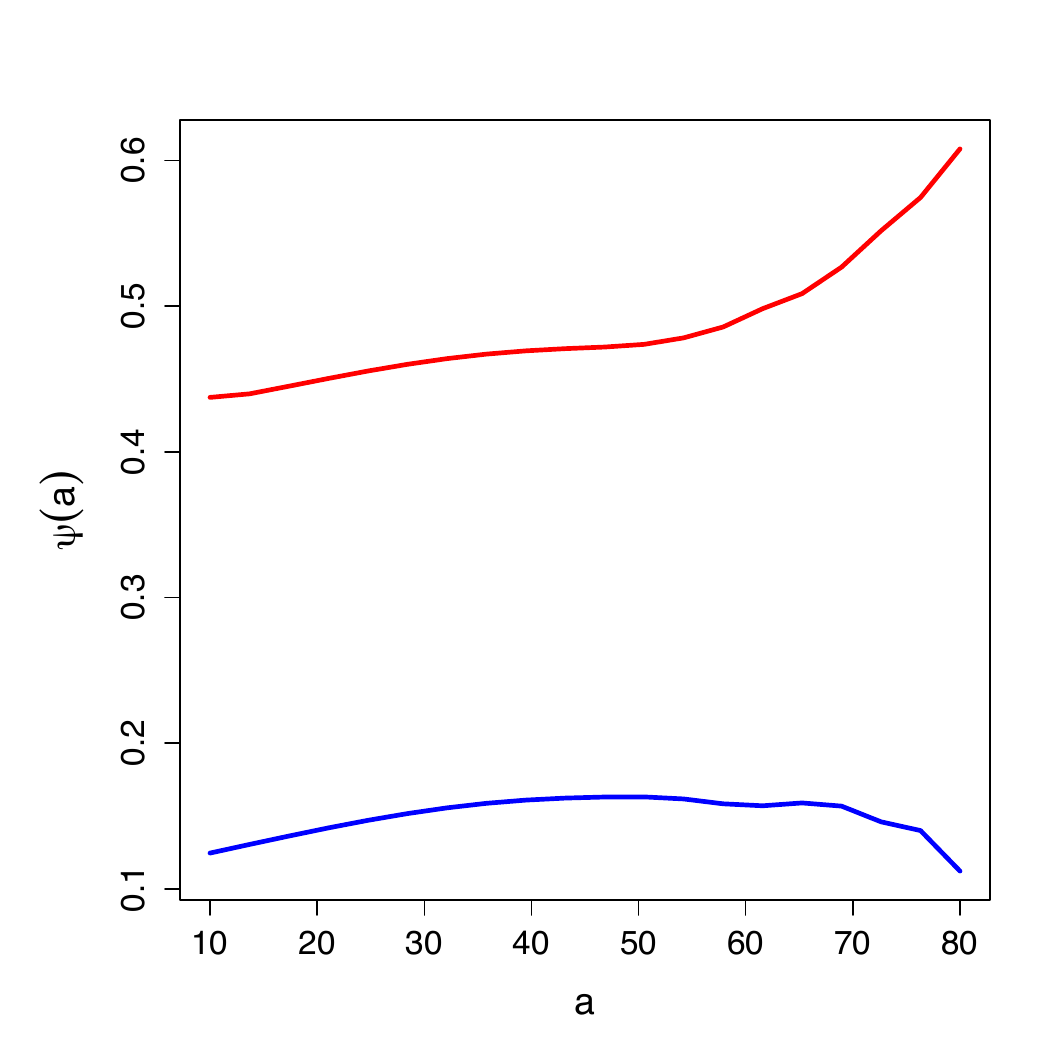}
\end{tabular}
\end{center}
\vspace{-.3in}
\caption{\em Chicago Pollution example. First line: Plugin. 
Second line: Semiparametric. Third line: Smoothed.}
\label{fig::chicago}
\end{figure}

Similarly to the synthetic example, Figure \ref{fig::chicago}
shows $L(a)$ and $U(a)$, for the Chicago data. The picture 
shows the results for the choices of $\delta$, $v$ and 
$\gamma$
The first row shows the plugin 
method, the second row is the semiparametric approach and  
the third is based on smoothing the indicator functions. 
The zero density regions are
near the boundary which results in wider bands at the edges.

\begin{figure}[H]
\begin{center}
\begin{tabular}{ccc}
\includegraphics[scale=.18]{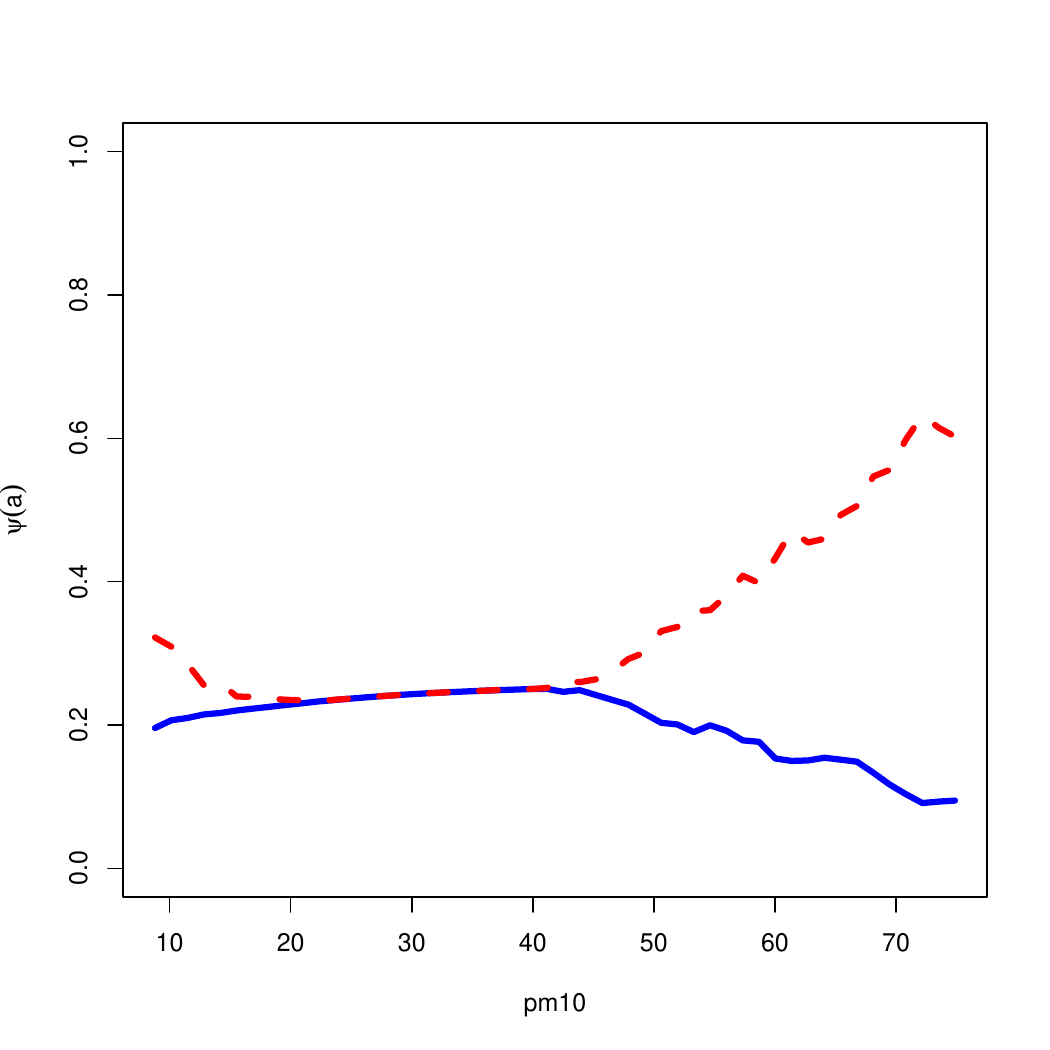} &
\includegraphics[scale=.18]{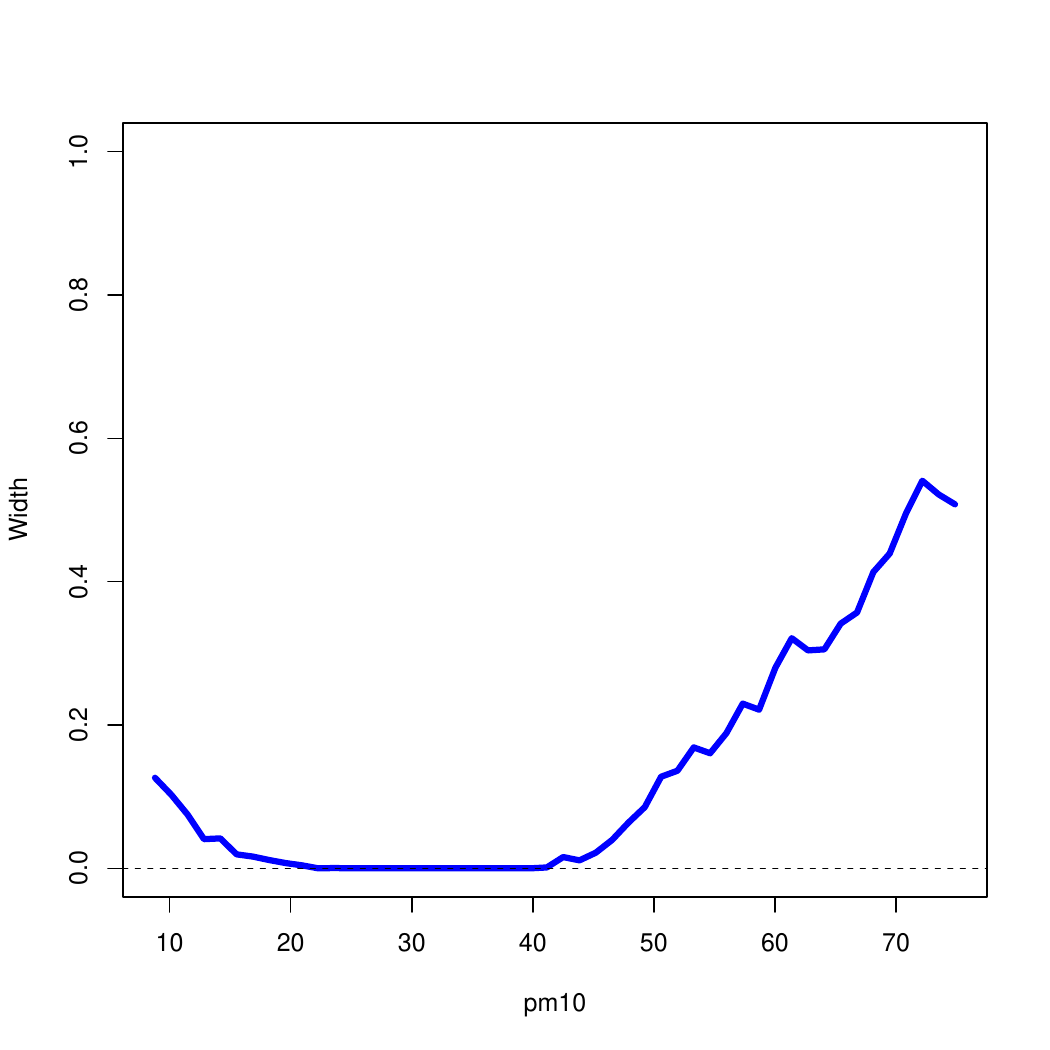} &
\includegraphics[scale=.18]{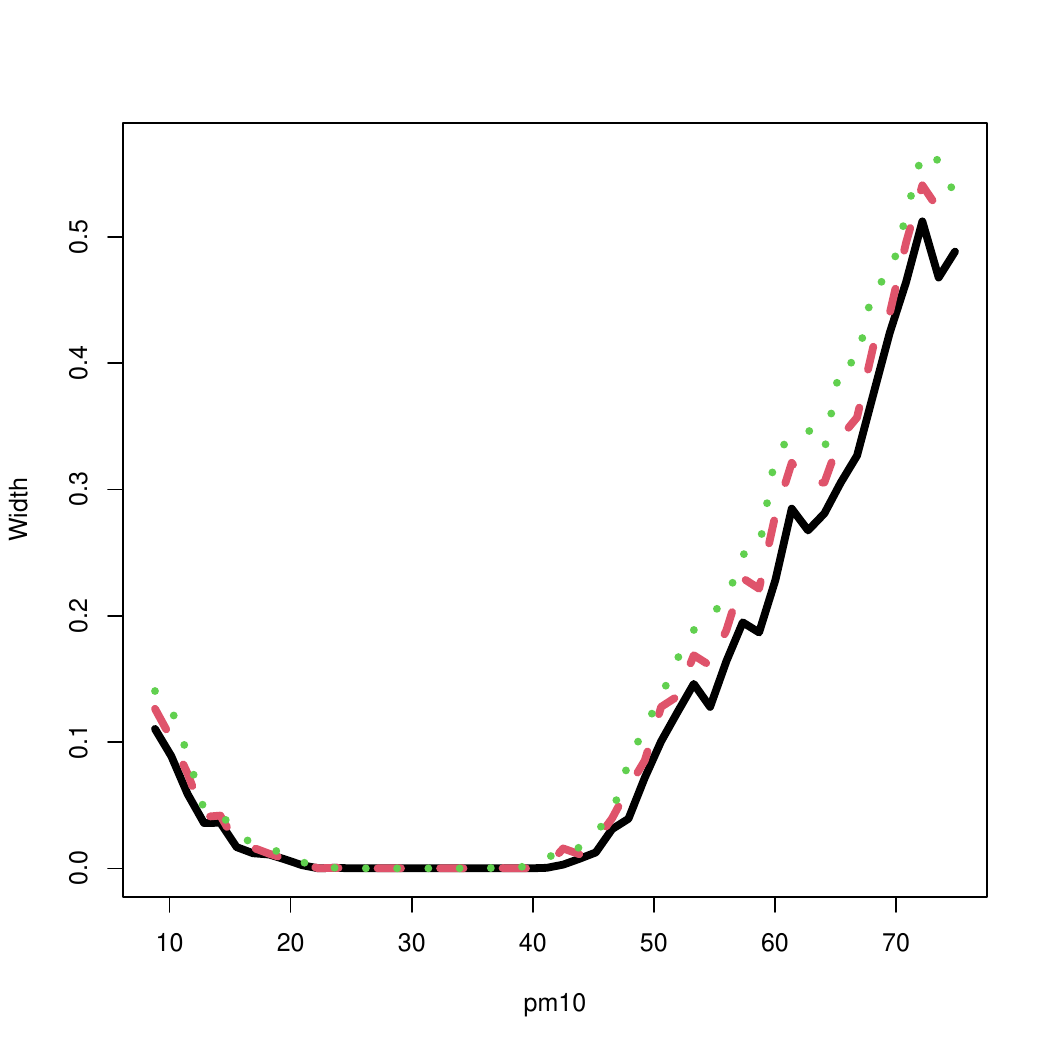} 
\end{tabular}
\end{center}
\caption{\em Pollution example, results from chatGPT.
Left: bounds.  Center:  Bounds width. 
Right: Bounds width as truncation parameter is varied.}
\label{fig::Chatchicago}
\end{figure}

To check the robustness of the analysis to our modeling 
choices we consider a different approach (suggested by chatGPT).
The outcome model is taken to be an additive model 
and the density is estimated using nearest neighbors 
(Figure \ref{fig::Chatchicago}).


\begin{figure}[h]
\begin{center}
\begin{tabular}{ccc}
\includegraphics[scale=.18]{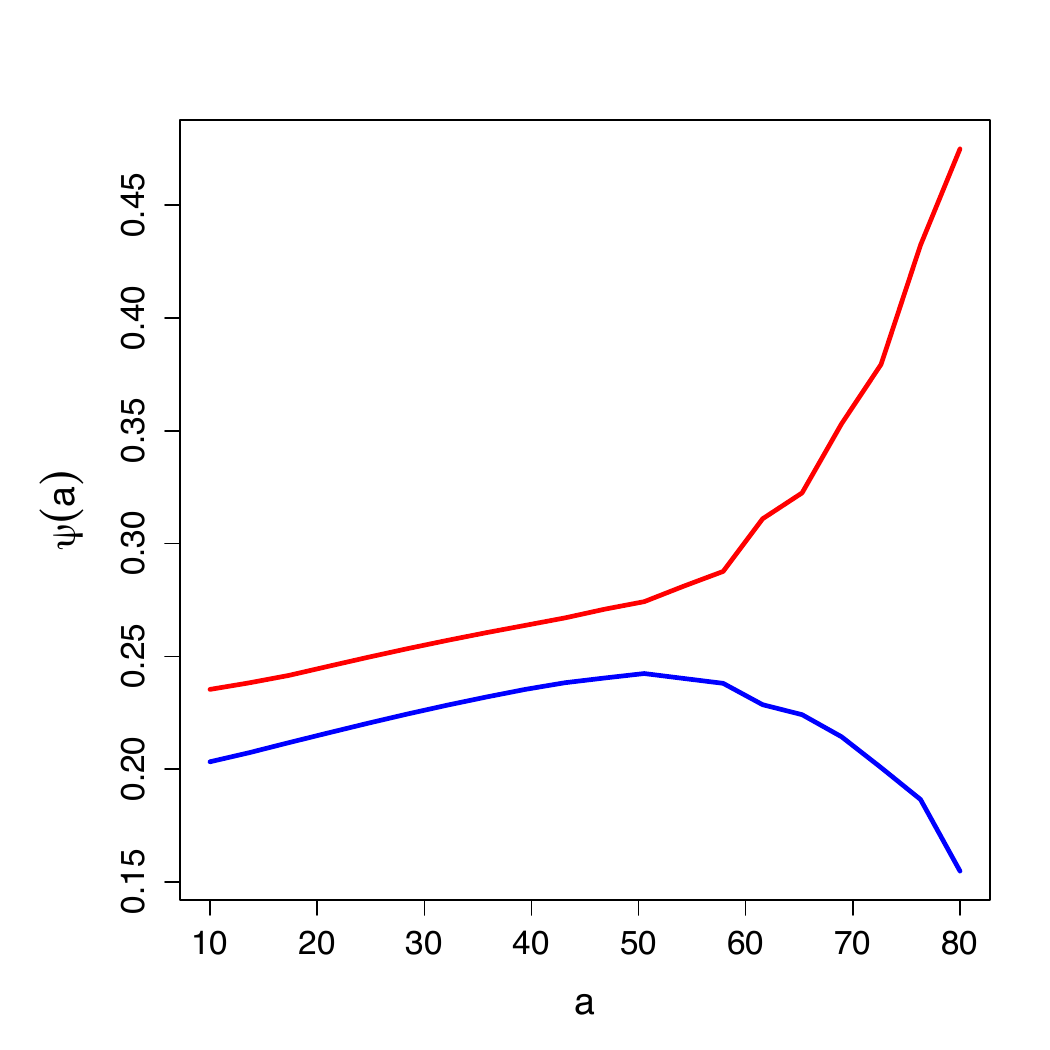} &
\includegraphics[scale=.18]{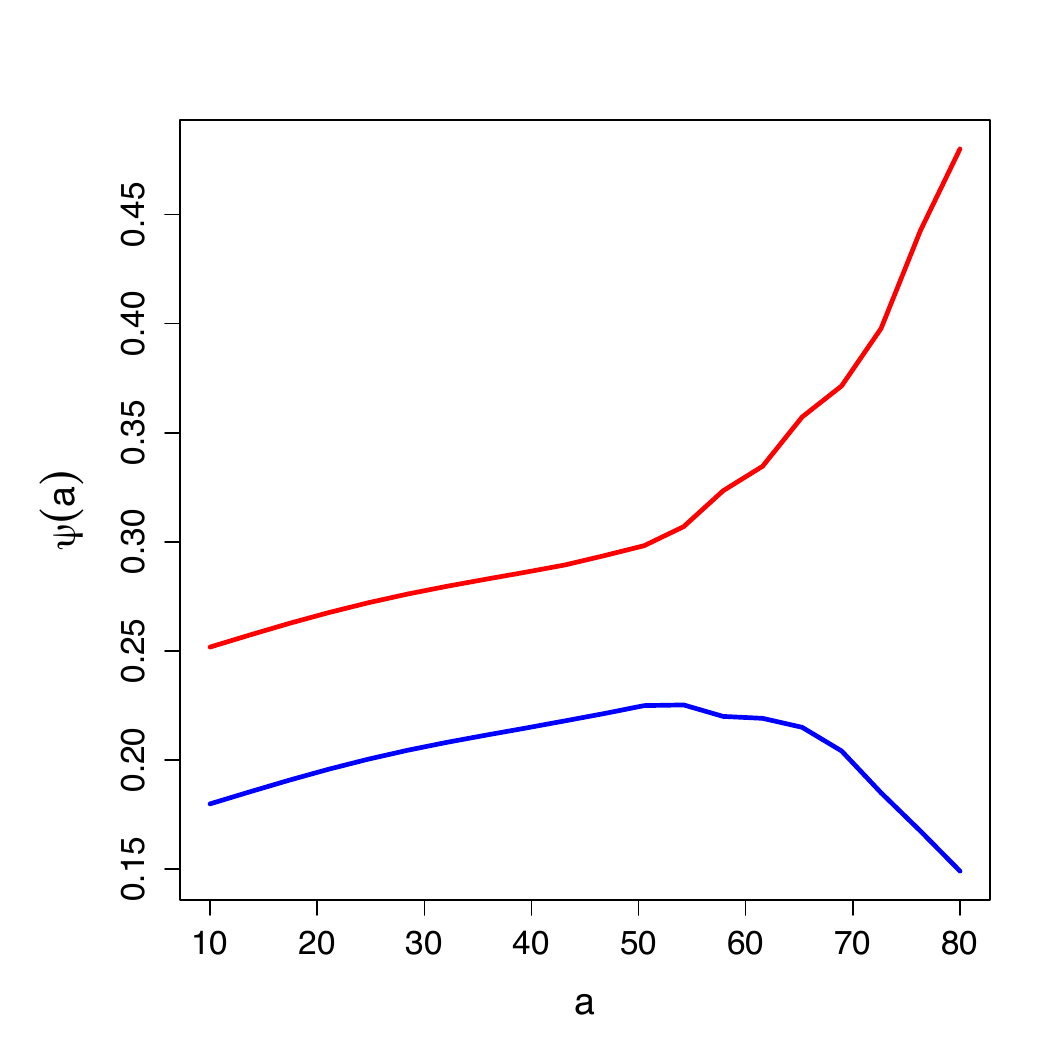} &
\includegraphics[scale=.18]{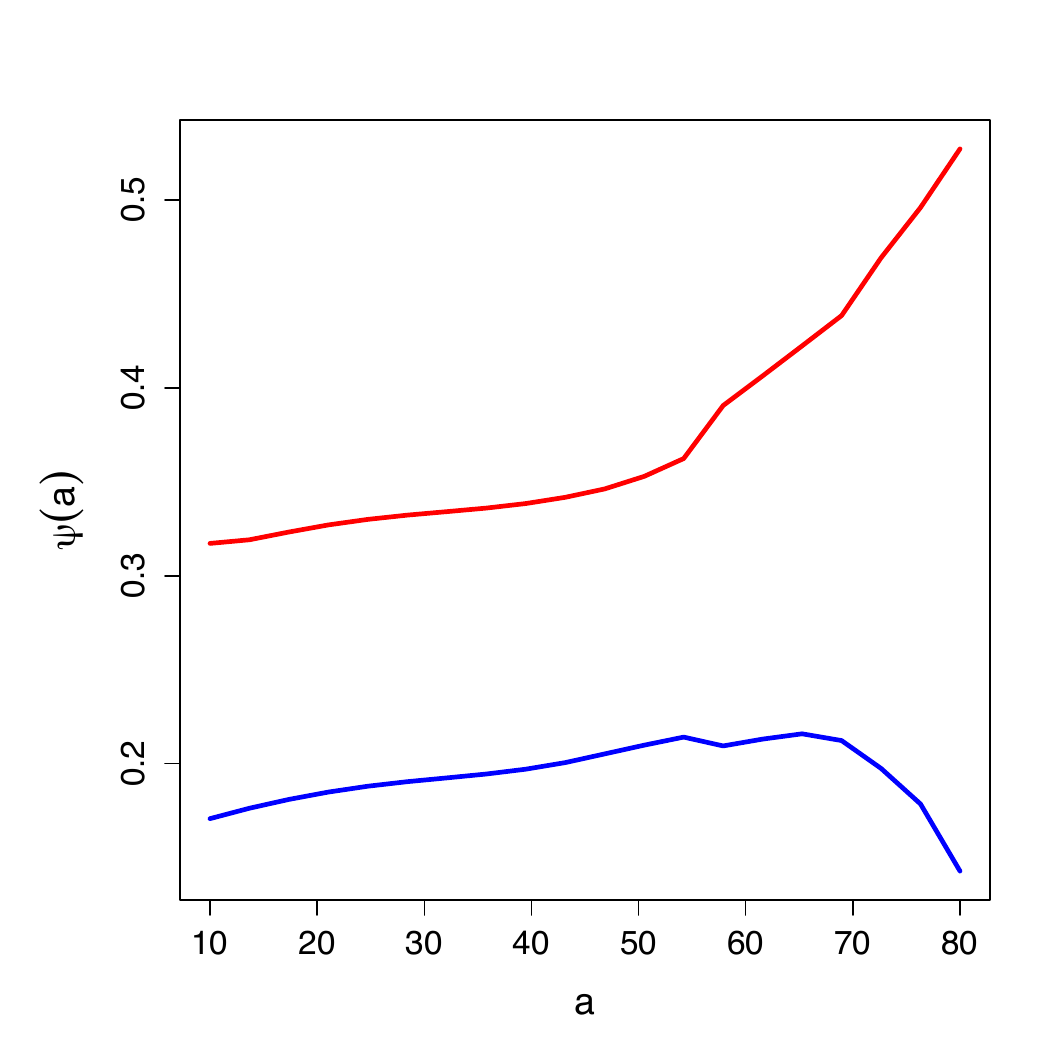}
\end{tabular}
\end{center}
\end{figure}
\vspace{-.3in} 
\begin{figure}[h]
\begin{center}
\begin{tabular}{ccc}
\includegraphics[scale=.18]{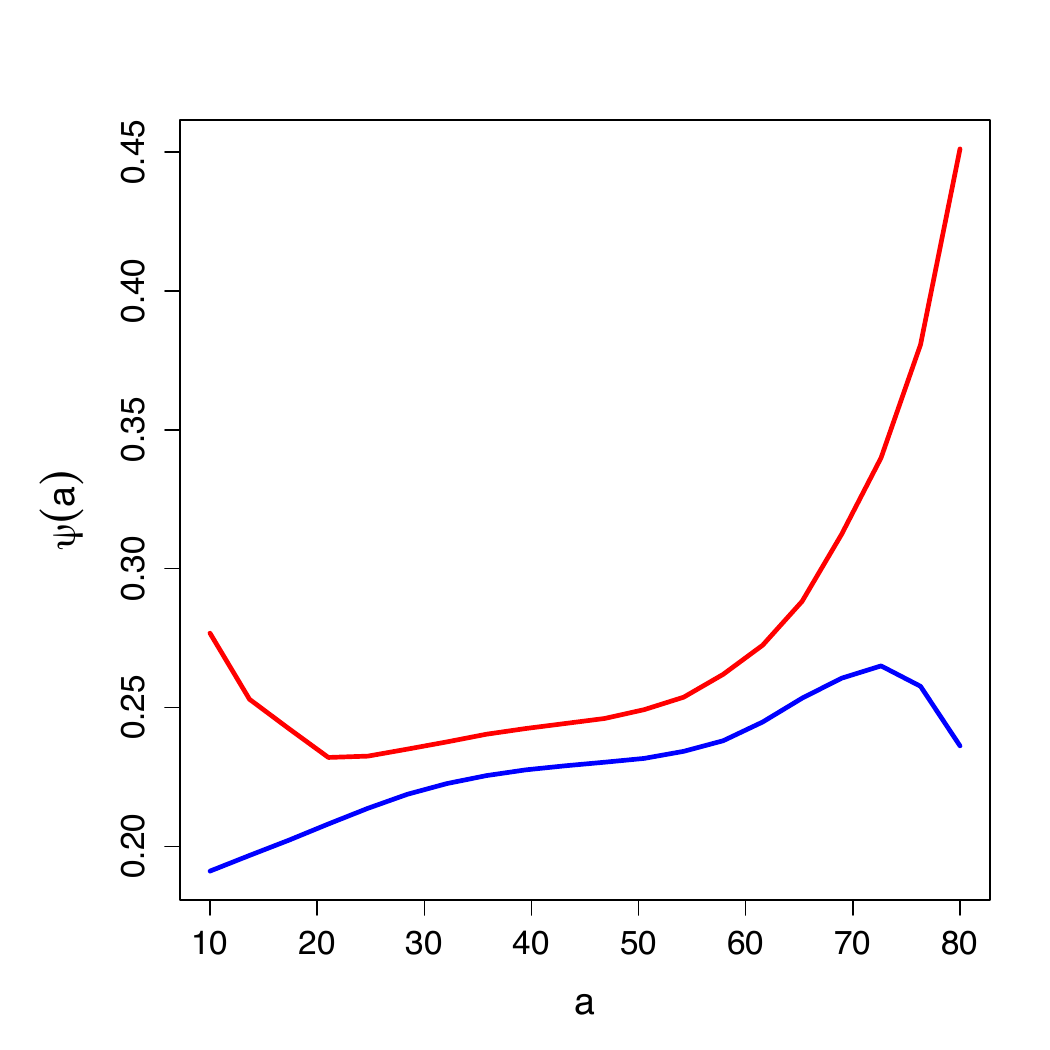} &
\includegraphics[scale=.18]{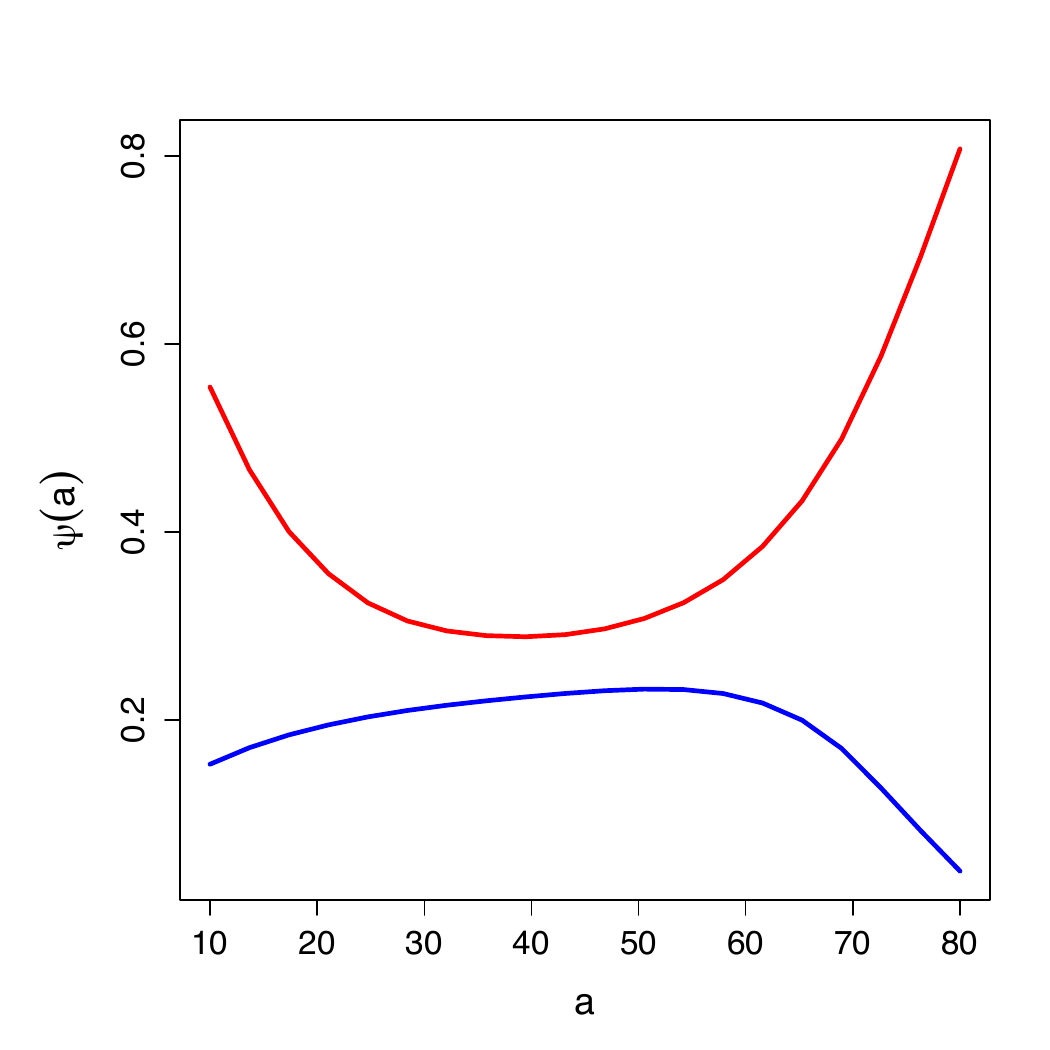} &
\includegraphics[scale=.18]{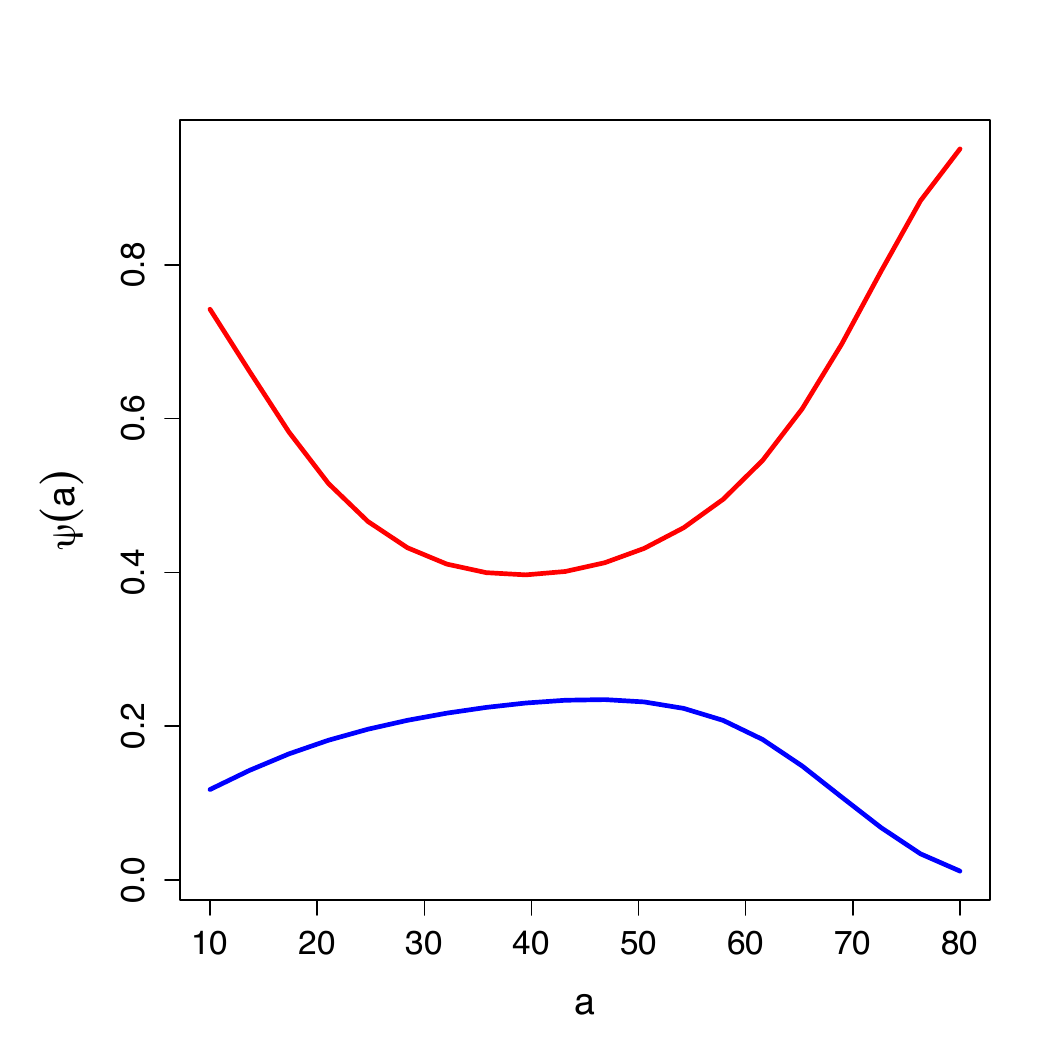}
\end{tabular}
\end{center}
\end{figure}
\vspace{-.3in}

These choices, especially the additive model,
are more restrictive and, as expected, lead to narrower bounds.
The left plot shows the width of the bounds.
The estimated bounds are in the central plot.
The right plot shows how the bounds change for three 
different choices of the truncation parameter. The
results are similar to previous analysis in the sense that
the greatest uncertainty is for high levels of pm10.

\section{Conclusion: Limitations and Extensions}
\label{section::conclusion}

We have shown how to bound causal effects
for continuous treatments
when positivity fails.
We considered both a nonparametric
and semiparametric approach.
We close with a few comments about limitations and extensions.

{\bf Unbounded $Y$.}
Our bounds on the causal effect
depend crucially on the assumption that $Y$ is bounded.
If $Y$ is unbounded, there are two possible strategies.
The first, is to estimate bounds on the truncated effect
$\E\bigl[Y(a) \bigm| |Y| \leq q_\tau\bigr]$
where $q_\tau$ is the $\tau$-quantile of $|Y|$.
One can report the bounds for several values of $\tau$.
Alternatively, consider the cdf $F_{Y(a)}$ of $Y(a)$.
Then
$$
F_{Y(a)}(y) = \int F(y|x,a) dP_X(x) = \int_{G_a} F(y|x,a) dP_X(x) + \int_{B_a} F(y|x,a) dP_x(x).
$$
Since $0 \leq F(y|x,a) \leq 1$, we can bound this as before.
And from this, we can bound the quantiles of $Y(a)$.
Thus, while we can't bound the mean we can still
get useful bounds.

\bigskip

{\bf Stochastic Treatment Effects.}
We used counterfactuals 
corresponding to setting $A$ to a specific value $a$.
More generally, we can consider an intervention that sets $A$
stochastically. For example we might draw $A$ from a specified
distribution $q(a|x)$.
A particular example, known as a modified treatment policy,
takes $A'\sim \pi(a|x)$ and transforms it
such as $A = A' - \delta$.
In this case, $q(a|x) = \pi(a+\delta |x)$.
Interestingly, when $A$ is binary, \cite{kennedy2019} showed that
certain stochastic treatment effects are easier to estimate
than traditional effects and in fact do not require positivity.
But for continuous $A$,
we can easily violate positivity.
If one uses stochastic interventions of the type
in \cite{schindl2026}, positivity problems are avoided.
But, for other types of interventions, there are still issues.
For example, if $A$ has compact support,
then $A-\delta$ will fall outside the support making
the effect not identified.
In these cases, we can still bound the effect
using the methods in this paper.
Specifically, the causal effect is
$$
\psi = \int\!\int_{G_a}\mu(x,a)q(a\mid x)\,dP_X(x)\,da
+\int\!\int_{B_a}\E[Y(a)\mid X=x]q(a\mid x)\,dP_X(x)\,da.
$$
The lower and upper bounds replace the second term by $m$ and $M$,
respectively, times $\int\!\int_{B_a}q(a\mid x)\,dP_X(x)\,da$.

\bigskip

{\bf Choosing Truncation Parameters.}
We tried different values of the truncation
parameters based on quantiles of the estimated densities.
Using the 0.01 quantile of the estimate of the function being truncated
seems like a simple, useful, practical choice.
It is tempting to let these truncation constants be data-dependent.
In \cite{susmann2025}
they compute bounds for various values of the truncation parameter
and choose the value that gives the narrowest bounds.
As a practical matter this seems to be quite reasonable.
But, in our experience,
that value tends to 0
which invalidates the theory.
\cite{ju2019} also discuss data-dependent choices of truncation.
It is not clear if the estimand
in \cite{susmann2025} is still pathwise differentiable
or asymptotically normal
and similarly for our estimators.
In fact, the results in \cite{ma2020}
suggest that the limiting distribution may be a stable law.
Finding a reliable, data-dependent method for
choosing truncation parameters while
preserving the central limit theorems is an open problem.

\bigskip

{\bf High Dimensions.}
In our example, $X$ was seven dimensional.
But there are many examples where $X$ can be very
high dimensional.
We expect that our approach would lead to
pessimistically large bounds in such cases.
How to deal with violations of positivity
in high-dimensional cases with
continuous $A$ is an important open problem.
When $A$ itself is multivariate, for example in 
longitudinal studies, positivity violations are even more
severe and this requires further attention.

\bigskip

{\bf AI Declaration.}
The main ideas in this paper are due to the authors
as is all the writing.
The proofs were a collaboration between the authors and chatGPT
(GPT-6).
In particular, 
the form of the asymptotic variance for the plugin estimator
was suggested by chatGPT.
Furthermore, chatGPT pointed out that the second truncation had to have a slightly different form
to ensure a uniform Taylor expansion.
The code is a mixture of the authors and chatGPT.
The exception is the secondary analysis of the pollution data
which was due to chatGPT.

\bibliography{paper}

\section*{Appendix}

\subsection{Confidence Band Approach}

Another approach is to construct
confidence bands on $f$ and $\mu$.
We find this leads to very wide bounds 
so we don't recommend this approach.
But for completeness, we explain the approach here.
Specifically, we find
$(\ell_f(x,a), u_f(x,a))$
and
$(\ell_\mu(x,a), u_\mu(x,a))$
for $0<\alpha_B<\alpha$, such that
\begin{equation}\label{eq::bands}
\begin{aligned}
P\bigl(\ell_f(x,a) \leq f(x,a) &\leq u_f(x,a)\ \ \mathrm{for\ all\ (x,a)}\bigr)\geq 1-\alpha_B/2+o(1)\\
P\bigl(\ell_\mu(x,a) \leq \mu(x,a) &\leq u_\mu(x,a)\ \ \mathrm{for\ all\ x\in G_a,\ a\in{\cal A}}\bigr)
\geq 1-\alpha_B/2 +o(1)  .
\end{aligned}
\end{equation}
Define
$$
\hat G_a^{-} = \{ x:\ \ell_f(x,a) > 0\},\ \ \
\hat B_a^{+} = \{ x:\ \ell_f(x,a) \le 0\}.
$$
On the event that
(\ref{eq::bands}) holds, we have
$$
\hat G_a^{-} \subset G_a,\ \ \ \ B_a \subset \hat B_a^+.
$$
Then we set
\begin{equation}\label{eq::hat}
\begin{aligned}
\hat U_a^{\,0} &=
\frac{1}{n}\sum_i u_\mu(X_i,a) I(X_i \in \hat G_a^-) +
\frac{M}{n}\sum_i I(X_i \in \hat B_a^+)\\
\hat L_a^{\,0} &=
\frac{1}{n}\sum_i \ell_\mu(X_i,a) I(X_i \in \hat G_a^-) +
\frac{m}{n}\sum_i I(X_i \in \hat B_a^+).
\end{aligned}
\end{equation}

Set $\alpha_X=\alpha-\alpha_B$ and
\[
d_n=(M-m)\sqrt{\frac{\log(2/\alpha_X)}{2n}},\qquad
\hat L_a=\hat L_a^{\,0}-d_n,\qquad
\hat U_a=\hat U_a^{\,0}+d_n.
\]
\begin{lemma}
If the simultaneous bands in \eqref{eq::bands} hold, then for each
fixed $a$,
\[
P(\hat L_a\le L(a)\le \E[Y(a)]\le U(a)\le\hat U_a)
\ge 1-\alpha+o(1).
\]
\end{lemma}

\begin{proof}
On the joint nuisance-band event, $\hat G_a^-\subset G_a$.
At each evaluation point the lower and upper summands in
\eqref{eq::hat} bound their oracle counterparts
$c+(\mu(X_i,a)-c)I(X_i\in G_a)$, for $c=m$ and $c=M$,
respectively. The oracle summands lie in $[m,M]$ and their means are
$L(a)$ and $U(a)$. By Hoeffding's inequality, their
sample averages deviate by
more than $d_n$ with joint failure probability at most $\alpha_X$.
A union bound with the nuisance-band event gives the claim.
\end{proof}

A debiased local polynomial estimator and a bootstrap critical value
can be used where their simultaneous coverage assumptions hold.
For example, for a density band with level $1-\alpha_B/2$, the critical
value should estimate the $1-\alpha_B/2$ quantile of the relevant
supremum error. A uniform regression band over the whole set $f>0$
requires separate justification where the density approaches zero.
One may instead use the trivial band $[m,M]$ outside a region where
uniform regression coverage can be established.

\subsection{Proofs}

In what follows we use the following notation.
For any function $g$,
$Pg = \int g(x) dP(x)$
and $P_n g = n^{-1}\sum_{i=n+1}^{2n}g(X_i)$.

{\bf Proof of Theorem \ref{thm:clt}}.
Let $\ell$
denote the common value of the bandwidths $b$ and $h$.
Let
$$
q_n=(nbh)^{-1/2}\ \ \ \ \mathrm{and}\ \ \ \ \eta_n = \ell^s + \sqrt{\log n/(n \ell^{d+1})}.
$$
Let $g = c + (\mu-c)\ind_{G_{a,v,\delta}}$ and
$\hat g = c + (\hat\mu-c)\ind_{\widehat G_{a,v,\delta}}$.
By (P3), $G_{a,v,\delta}=G_{a,v}$. Hence $\psi=Pg$ and
$\hat\psi=P_n\hat g$, and
$$
\hat\psi-\psi=(P_n-P)\hat g+T_1+T_2+T_3,
$$
where
$$
T_1=\int_{G_{a,v,\delta}}(\hat\mu-\mu)\,dP_X,\quad
T_2=\int(\mu-c)(\ind_{\widehat G_{a,v,\delta}}-\ind_{G_{a,v,\delta}})\,dP_X,\quad
T_3=\int(\hat\mu-\mu)(\ind_{\widehat G_{a,v,\delta}}-\ind_{G_{a,v,\delta}})\,dP_X.
$$
Conditional on the first half, $(P_n-P)\hat g$ is a centered
average of bounded iid variables, so it is
$O_P(n^{-1/2})=o_P(q_n)$.
Lemmas \ref{lem:uniformpi} and \ref{lem:symdiff}
imply that
$\P(\widehat G_{a,v,\delta}\Delta G_{a,v}\subset U)\to1$.
On $U$, standard uniform kernel bounds give
$$
\sup_U(|\hat f-f|+|\hat r-r|+|\hat p-p|)=O_P(\eta_n),
$$
and the corresponding sum of uniform errors of the $x$-gradients is $O_P(\delta_n)$, where
$$
\delta_n=\ell^{s-1}+\sqrt{\log n/(n\ell^{d+3})}.
$$
The bandwidth conditions imply $\delta_n=o(1)$ and
$$
\ell^s+\eta_n^2+\eta_n\delta_n=o(q_n).
$$

By Lemma \ref{lemma::kernel},
$$
T_1=O_P(\ell^s+(nh)^{-1/2}+\eta_n^2)=o_P(q_n).
$$
For $T_3$, Lemma \ref{lem:symdiff} gives $P_X(\widehat G_{a,v,\delta}\Delta G_{a,v,\delta})=O_P(\eta_n)$ and, with arbitrarily high probability for sufficiently large fixed $L$,
$$
\widehat G_{a,v,\delta}\Delta G_{a,v,\delta}\subset\{x\in U:|\pi(a|x)-v|\le L\eta_n\}.
$$
On this band $f$ is bounded away from zero, and the uniform kernel bounds give $\sup_{\widehat G_{a,v,\delta}\Delta G_{a,v}}|\hat\mu-\mu|=O_P(\eta_n)$. Thus
$$
|T_3|\leq\sup_{\widehat G_{a,v,\delta}\Delta G_{a,v}}|\hat\mu-\mu|
P_X(\widehat G_{a,v,\delta}\Delta G_{a,v,\delta})=O_P(\eta_n^2)=o_P(q_n).
$$

$T_2$ is the difference of the two propensity indicators with weight
$(\mu-c)p$. Apply Lemma \ref{lem:coarea} with $e=\hat\pi-\pi$.
The weight is $C^1$ near the band since $f$ is bounded away from zero there. 
Write $w(z)=(\mu(z,a)-c)/\|\nabla\pi(z)\|$. Then
$$
T_2=\int_{\Gamma_a}w(z)p(z)(\hat\pi-\pi)(z)\,d\Hh(z)+O_P(\eta_n^2+\eta_n\delta_n).
$$
Uniformly on $\Gamma_a$,
$$
p(\hat\pi-\pi)=\frac{p}{\hat p}(\hat f-f)-\frac{f}{\hat p}(\hat p-p)
=(\hat f-f)-\pi(\hat p-p)+O_P(\eta_n^2).
$$
Consequently,
$$
T_2=\int_{\Gamma_a}w(\hat f-f)\,d\Hh-v\int_{\Gamma_a}w(\hat p-p)\,d\Hh+o_P(q_n).
$$
The second integral is $O_P(b^s+(nb)^{-1/2})=o_P(q_n)$.
It follows that
\begin{align*}
T_2&=\int_{\Gamma_a}w(z)(\hat f-f)(z,a)\,d\Hh(z)+o_P(q_n)\\
&=\frac1n\sum_{i=1}^n H(X_i,A_i)-\int_{\Gamma_a}w(z)f(z,a)\,d\Hh(z)+o_P(q_n),
\end{align*}
where
$$
H(X,A)=K_{A,h}(a-A)\int_{\Gamma_a}w(z)K_{X,b}(z-X)\,d\Hh(z).
$$
Note that
$$
\E [H(X,A)]-\int_{\Gamma_a}w(z)f(z,a)\,d\Hh(z)=O(b^s+h^s)=o(q_n).
$$
So
$$
\hat\psi-\psi=\frac{1}{n}\sum_{i=1}^n(H(X_i,A_i)-\E H(X,A))+o_P(q_n).
$$
Lemma \ref{lemma::levelset} shows that $bh\operatorname{Var}(H)\to V_v$ and $\|H\|_\infty=O((bh)^{-1})$.
The triangular-array Lindeberg condition follows since
$\sqrt{bh/n}\|H-\E H\|_\infty=O((nbh)^{-1/2})=o(1)$.
If $V_v=0$, Chebyshev's inequality gives convergence to zero in probability; otherwise the triangular-array central limit theorem gives the stated normal limit. $\Box$

\begin{lemma}
\label{lemma::kernel}
Under (P1)--(P5), with $\eta_n$ as in the proof of Theorem \ref{thm:clt},
$$
\int_{G_{a,v}}(\hat\mu-\mu)p\,dx=O_P(\ell^s+(nh)^{-1/2}+\eta_n^2).
$$
\end{lemma}

\begin{proof}
On $G_{a,v}$, $f\ge v\delta$, and the local uniform kernel bounds and wider
clipping interval imply that stabilization and clipping are inactive
with probability tending to one. Taylor expansion gives uniformly
$$
\hat\mu-\mu=(\hat r-r)/f-\mu(\hat f-f)/f+O_P(\eta_n^2).
$$
The integrated linear terms have bias $O(\ell^s)$. Their centered part is an average of centered iid variables of the form
$$
L_i=K_{A,h}(a-A_i)\int_{G_{a,v}}\frac{p(x)}{f(x,a)}(Y_i-\mu(x,a))K_{X,b}(x-X_i)\,dx.
$$
Write $L_i=K_{A,h}(a-A_i)B_i$, where $B_i$ denotes the integral above. Since $p/f=1/\pi\le 1/v$ on $G_{a,v}$ and $|Y_i-\mu(x,a)|\le M-m$ almost surely,
\begin{align*}
|B_i|&\le \frac{M-m}{v}\int_{G_{a,v}} b^{-d}|K_X((x-X_i)/b)|\,dx \leq
\frac{M-m}{v}\int_{\mathbb R^d}|K_X(u)|\,du=:C_0.
\end{align*}
Standard kernel calculations imply that
$\operatorname{Var}(L_i)\le \E L_i^2 \leq
\frac{C_0^2\|p_A\|_\infty\|K_A\|_2^2}{h}.$
So
$$
\operatorname{Var}\left(\frac1n\sum_{i=1}^n(L_i-\E L_i)\right)
=\frac{\operatorname{Var}(L_1)}{n}=O((nh)^{-1}).
$$
The integrated remainder is $O_P(\eta_n^2)$, proving the claim.
\end{proof}

\begin{lemma}
\label{lem:uniformpi}
Under (P1)--(P5), $\widehat f(\cdot,a)$ is uniformly consistent on $D$,
and $\widehat p$ is uniformly consistent on each compact subset
$C$ of $\operatorname{int}(D)$. Consequently,
\[
\sup_{\{x\in C:p(x)\ge\delta/2\}}
|\widehat\pi(a\mid x)-\pi(a\mid x)|=o_P(1).
\]
On $U$, $\sup_U|\widehat\pi-\pi|=O_P(\eta_n)$.
\end{lemma}
\begin{proof}
Standard kernel bounds then give the two consistency
statements. On $\{x\in C:p(x)\ge\delta/2\}$, the estimated denominator
is bounded below by $3\delta/8$ with probability tending to one, so
the ratio is uniformly consistent there. The local rate on $U$
follows from (P2)--(P4).
\end{proof}

\begin{lemma}
\label{lem:symdiff}
Under (P1)--(P5), with $\eta_n$ as in the proof of Theorem \ref{thm:clt},
$$
\P(\widehat G_{a,v,\delta}\Delta G_{a,v,\delta}\subset U)\to1,
\qquad P_X(\widehat G_{a,v,\delta}\Delta G_{a,v,\delta})=O_P(\eta_n).
$$
Moreover, for every $\epsilon>0$ there is a fixed $L<\infty$ such that, 
for all sufficiently large $n$, with probability at least $1-\epsilon$,
$$
\widehat G_{a,v,\delta}\Delta G_{a,v,\delta}\subset\{x\in U:|\pi(a|x)-v|\le L\eta_n\}.
$$
\end{lemma}

\begin{proof}
By (P3) $G_{a,v} \subset B \subset U$ and $p > \delta$ on $U$ so $G_{a,v,\delta} = G_{a,v}$.
Continuity of the zero-extended $f$ implies that $f(x,a)=0$ on
$\partial D$ and that $f(x,a)<v\delta/2$ in a sufficiently thin
strip inside $D$ next to $\partial D$. Choose the strip disjoint
from $\overline U$. By Lemma \ref{lem:uniformpi}, with probability
tending to one, $\widehat f(x,a)<v\delta$ throughout the strip.
No point there can be retained, since retention requires
$\widehat f>v\widehat p>v\delta$. On the remaining compact interior
set, uniform consistency of $\widehat p$ implies that retention
requires $p>\delta/2$ with probability tending to one. On this
region the same lemma yields $|\widehat\pi-\pi|<\rho/2$ uniformly
with probability tending to one. Outside $B$, $\pi<v-\rho$.
Consequently, $\widehat G_{a,v,\delta}\subset B$ with probability
tending to one. Moreover, every point of $G_{a,v}$ belongs to $B$,
and $\widehat p>\delta$ on $B$ with probability tending to one.
Thus both sets are contained in $B\subset U$ and the marginal
truncation is inactive there. On $U$, the local uniform kernel
bounds give $\sup_U|\widehat\pi-\pi|=O_P(\eta_n)$.
At any point of the symmetric difference,
$|\pi-v|\le|\widehat\pi-\pi|$. Hence, for each
$\epsilon>0$, the symmetric difference is contained in
$\{x\in U:|\pi(x)-v|\le L\eta_n\}$ with probability
at least $1-\epsilon$ for some fixed $L$.
Write
$\Gamma_{a,v+t} = \{x:\ \pi(a|x) = v+t\}$.
For small
$0 < r \leq \tau < \rho$,
the coarea formula gives
\begin{align*}
P_X(|\pi(X)-v|\le r)
&=\int_{-r}^r\int_{\Gamma_{a,v+t}}\frac{p(x)}{\|\nabla\pi(x)\|}\,d\Hh(x)\,dt\\
&=\int_{-r}^r\int_{\Gamma_a}
\frac{p(\Phi_t(z))J_t(z)}{\|\nabla\pi(\Phi_t(z))\|}\,d\Hh(z)\,dt\\
&\le C r
\end{align*}
where $\Phi_t$ and $J_t$ are defined
in the proof of the next lemma.
The last bound follows from boundedness of $p$, the gradient lower bound, the uniform bound on $J_t$ and finiteness of $\Hh(\Gamma_a)$. Since $\eta_n\to0$, on the inclusion event above we have $P_X(\widehat G_{a,v,\delta}\Delta G_{a,v})\le CL\eta_n$ for sufficiently large $n$. This proves the stochastic order.
\end{proof}

The next two lemmas
give some geometric results that we need.
Similar calculations can be found in
\cite{chen2017, qiao2021}.

\begin{lemma}
\label{lem:coarea}
Under (P3), let $w$ be $C^1$ near $\Gamma_a$ and integrable on $U$. Define
$$
T(e)=\int_U w(x)\big[\ind\{\pi(a|x)+e(x)>v\}-\ind\{\pi(a|x)>v\}\big]dx.
$$
Let
$\epsilon = \sup_{x\in U} |e(x)|$ and
$\delta = \sup_{x\in U} ||\nabla e(x)||$.
For sufficiently small $\epsilon$ and $\delta$,
$$
T(e)=\int_{\Gamma_a}\frac{w(z)e(z)}{\norm{\nabla\pi(z)}}\,d\Hh(z)+R(e),
\qquad |R(e)|\leq C(\epsilon^2+\epsilon\delta).
$$
\end{lemma}

\begin{proof}
Let $\Gamma_{v+t}=\{x\in U:\pi(a|x)=v+t\}$.
By the coarea formula,
\begin{align*}
T(e)=\int_{-\eta}^{\eta}\int_{\Gamma_{v+t}}
\frac{w(x)}{\norm{\nabla\pi(a|x)}}
\big[\ind\{t+e(x)>0\}-\ind\{t>0\}\big]\,d\Hh(x)\,dt.
\end{align*}
Let
$\Phi_t(z)$ denote the gradient flow of $\pi$.
Thus,
$$
\frac{d}{dt}\Phi_t(z)=\frac{\nabla\pi(\Phi_t(z))}{\norm{\nabla\pi(\Phi_t(z))}^2},\qquad \Phi_0(z)=z.
$$
By the chain rule, $d\pi(\Phi_t(z))/dt=1$, so for $z\in \Gamma_a$,
$\pi(\Phi_t(z))=v+t$.
See Figure \ref{fig::flow}.

\begin{figure}[ht]
\centering
\begin{tikzpicture}[scale=1.05,>=Stealth]
\fill[blue!8] (155:3.0) arc (155:25:3.0) -- (25:3.45) arc (25:155:3.45) -- cycle;
\foreach \r in {2.1,2.55,3.45,3.9}{\draw[blue!35,thick] (155:\r) arc (155:25:\r);}
\draw[blue!75!black,very thick] (155:3) arc (155:25:3);
\foreach \a in {55,75,105,125}{\draw[teal!80!black,dashed,thick,->] (\a:2.05)--(\a:4.05);}
\fill[blue!75!black] (75:3) circle (2pt) node[below right,black] {$z$};
\fill[teal!80!black] (75:3.45) circle (2pt) node[above right,black] {$\Phi_t(z)$};
\node[right] at (25:3) {$\Gamma_a$};
\node[right] at (25:3.45) {$\Gamma_{v+t}$};
\node[right] at (25:2.55) {$\Gamma_{v-t}$};
\node[right] at (25:2.1) {$\Gamma_{v-2t}$};
\node[right] at (25:3.9) {$\Gamma_{v+2t}$};
\draw[teal!80!black,dashed,thick,->] (-2.8,0.3)--(-2.0,0.3) node[right,black] {Flow between level sets};
\end{tikzpicture}
\caption{\em Schematic of the flow between nearby level surfaces. 
The trajectories are normal to the surfaces.}
\label{fig::flow}
\end{figure}
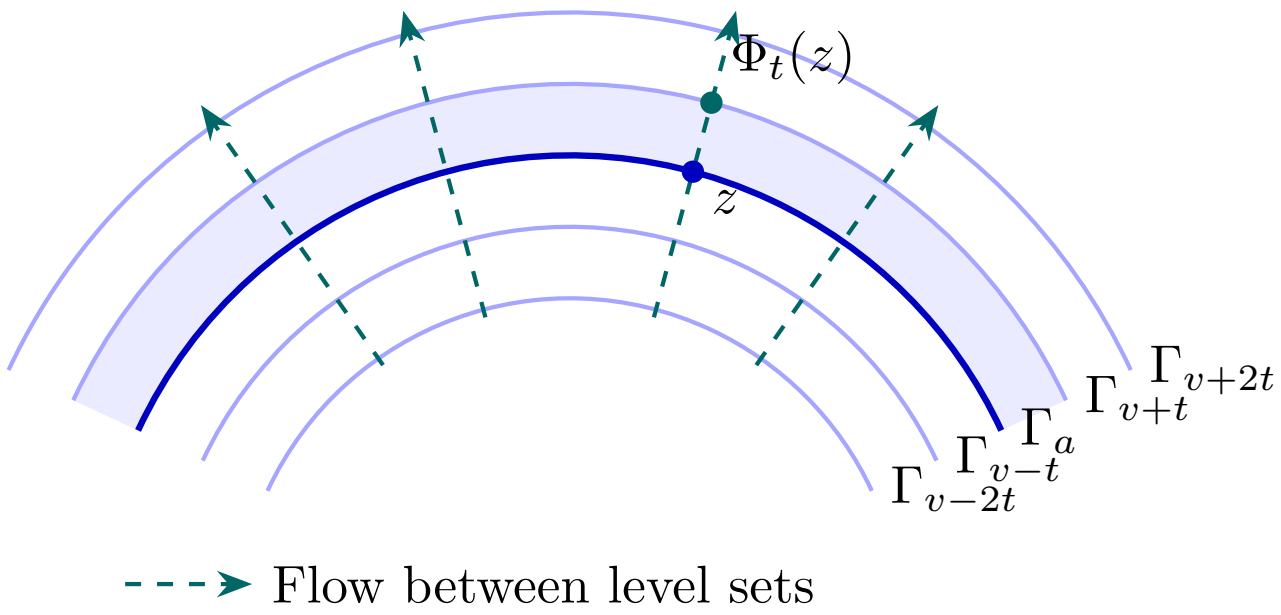

Let $J_t(z)$ be the Jacobian of $\Phi_t$. 
A standard fact about the Jacobian of a flow is that, uniformly in $z\in \Gamma_a$, 
$$
\norm{\Phi_t(z)-z}=O(|t|),\qquad J_t(z)=1+O(|t|).
$$
Define
$$
W(z,t)=\frac{w(\Phi_t(z))}{\norm{\nabla\pi(\Phi_t(z))}}J_t(z).
$$
Then $W(z,t)=W(z,0)+O(|t|)$ uniformly, where $W(z,0)=w(z)/\norm{\nabla\pi(z)}$. Changing variables 
and applying Fubini gives
\begin{align*}
T(e)=\int_{\Gamma_a}\int_{-\eta}^{\eta}W(z,t)
\big[\ind\{t+e(\Phi_t(z))>0\}-\ind\{t>0\}\big]dt\,d\Hh(z).
\end{align*}

Next we replace
$W(z,t)$ by $W(z,0)$.
This incurs an error bounded by a constant times
$\int_{-\epsilon}^{\epsilon}|t|\,dt=\epsilon^2$.
Along the gradient flow,
$$
|e(\Phi_t(z))-e(z)|\leq C\delta|t|\leq C\delta\epsilon
$$
for $|t|\leq\epsilon$. The indicators $\ind\{t+e(\Phi_t(z))>0\}$ and $\ind\{t+e(z)>0\}$ can differ only in this band and only when
$|t+e(z)|\leq C\delta\epsilon.$
The length of this interval is at most $2C\delta\epsilon$. Since $W(z,0)$ is bounded, the resulting error is $O(\epsilon\delta)$. Consequently,
\begin{align*}
T(e)&=\int_{\Gamma_a}\frac{w(z)}{\norm{\nabla\pi(z)}}
\int_{-\eta}^{\eta}\big[\ind\{t+e(z)>0\}-\ind\{t>0\}\big]dt\,d\Hh(z) \quad+O(\epsilon^2+\epsilon\delta).
\end{align*}
Finally, note that,
for $|r|<\eta$,
$\int_{-\eta}^{\eta}\big[\ind\{t+r>0\}-\ind\{t>0\}\big]dt=r.$
Taking $r=e(z)$ proves the result.
\end{proof}

\begin{lemma}
\label{lemma::levelset}
Under (P1)--(P4), let $w$ be any continuous function on $\Gamma_a$ and define
$$
I_b(X)=\int_{\Gamma_a}w(z)K_{X,b}(z-X)d\Hh(z),\qquad
H_{b,h}(X,A)=K_{A,h}(a-A)I_b(X).
$$
Let $R$ be a radius containing the support of $K_X$. For small $b$, $I_b(X)=0$ if $\operatorname{dist}(X,\Gamma_a)>Rb$, and uniformly on the remaining tube,
$$
I_b(X)=b^{-1}w(z_X)k_\perp(u_X/b)+o(b^{-1}),
$$
where $z_X$ is the nearest point on $\Gamma_a$,
$u_X=\langle X-z_X,\nu(z_X)\rangle$, and
$\nu(z_X)=\nabla\pi(z_X)/\|\nabla\pi(z_X)\|$.
Here $k_\perp(u)=\int_{\mathbb R^{d-1}}K_X(s,u)\,ds$.
Moreover, $\|I_b\|_\infty=O(b^{-1})$, $\|H_{b,h}\|_\infty=O((bh)^{-1})$,
$\E H_{b,h}=O(1)$, and
$$
bh\operatorname{Var}(H_{b,h})\to
\|K_A\|_2^2\|k_\perp\|_2^2\int_{\Gamma_a}w(z)^2f(z,a)\,d\Hh(z).
$$
\end{lemma}

\begin{proof}
Consider a small 
tubular neighborhood of $\Gamma_a$.
For $X$ in the tube we have
$$
X=z_X+u_X\nu(z_X).
$$
See Figure \ref{fig::levelset}

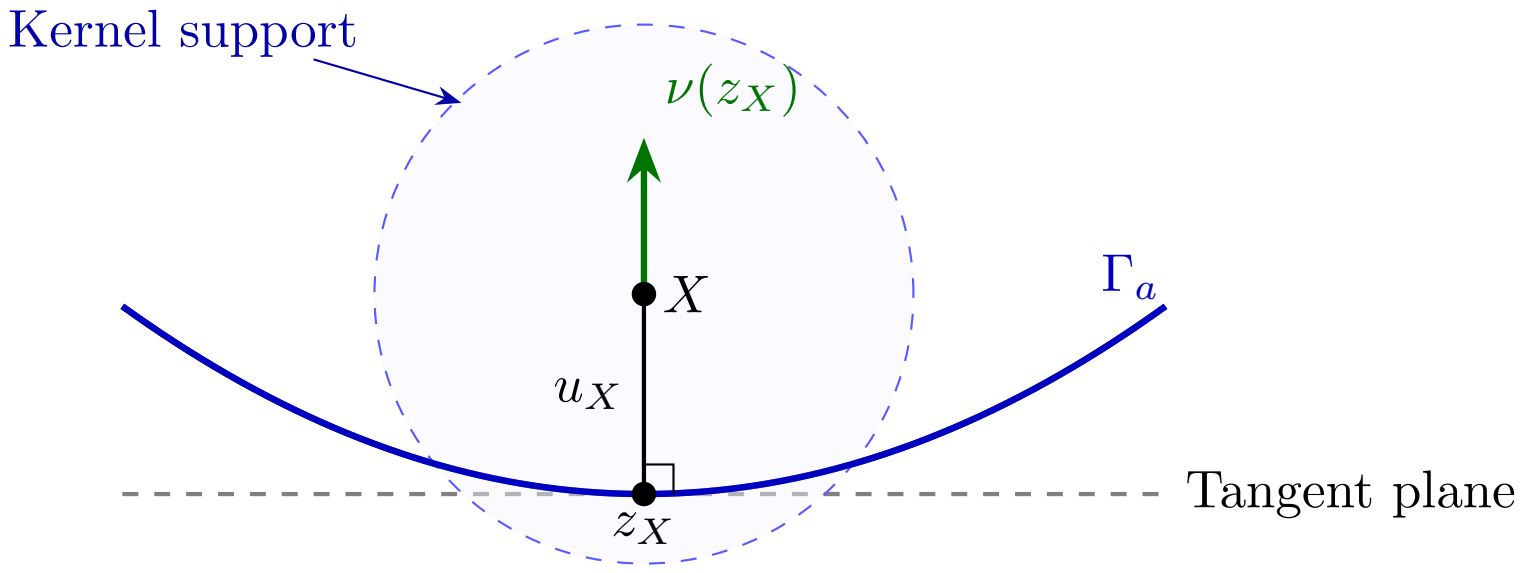
\begin{figure}[ht]
\centering
\begin{tikzpicture}[scale=1.15,>=Stealth]
\draw[blue!75!black,very thick,domain=-3:3,samples=80] plot (\x,{0.12*\x*\x});
\draw[dashed,gray,thick] (-3,0)--(3,0) node[right,black]{Tangent plane};
\draw[blue!65,dashed,fill=blue!4,fill opacity=.45] (0,1.15) circle (1.55);
\draw[blue!75!black,very thick,domain=-3:3,samples=80] plot (\x,{0.12*\x*\x});
\draw[thick] (0,0)--(0,1.15) node[midway,left]{$u_X$};
\draw[green!45!black,very thick,->] (0,1.15)--(0,2.05) node[above right]{$\nu(z_X)$};
\draw (0,.17)--(.17,.17)--(.17,0);
\fill (0,0) circle (2pt) node[below]{$z_X$};
\fill (0,1.15) circle (2pt) node[right]{$X$};
\node[blue!75!black] at (2.8,1.25) {$\Gamma_a$};
\node[blue!65!black] at (-2.65,2.65) {Kernel support};
\draw[blue!65!black,->] (-1.9,2.5)--(-1.05,2.25);
\end{tikzpicture}
\caption{\em Local geometry for $d=2$. The kernel is centered at $X$; the surface is approximated by its 
tangent plane at $z_X$. The normal arrow is translated along the normal line for readability.}
\label{fig::levelset}
\end{figure}

Let $B_X$ be a $d\times(d-1)$ matrix whose columns form an orthonormal basis of the tangent space at $z_X$.
Thus $B_X^TB_X=I_{d-1}$ and $B_X^T\nu(z_X)=0$. 
Locally, $z\in \Gamma_a$ can be written as
$$
z(t)=z_X+B_Xt+r_X(t)\nu(z_X),\qquad t\in\mathbb R^{d-1},
$$
where $r_X(0)=0$, $\nabla r_X(0)=0$, and $r_X(t)=O(\|t\|^2)$ and
$$
d\Hh(z)=\sqrt{1+\|\nabla r_X(t)\|^2}\,dt=(1+O(\|t\|^2))\,dt.
$$
Substituting $z(t)=z_X+B_Xt+r_X(t)\nu(z_X)$ gives
\begin{align*}
I_b(X)=b^{-d}\int &w(z(t))K_X\left(\frac{B_Xt}{b}+\frac{r_X(t)-u_X}{b}\nu(z_X)\right)\\
&\times(1+O(\|t\|^2))\,dt.
\end{align*}
Set $t=bs$. Then $dt=b^{d-1}ds$ and $r_X(bs)/b=O(b\|s\|^2)$. Hence
\begin{align*}
I_b(X)=b^{-1}\int &w(z(bs))K_X\left(B_Xs-\frac{u_X}{b}\nu(z_X)+\frac{r_X(bs)}b\nu(z_X)\right)\\
&\times(1+O(b^2\|s\|^2))\,ds.
\end{align*}
Uniform continuity of $w$ and $K_X$ then gives
$$
I_b(X)=\frac{w(z_X)}b\int_{\mathbb R^{d-1}}K_X\left(B_Xs-\frac{u_X}b\nu(z_X)\right)ds+o(b^{-1}).
$$
The matrix $(B_X,\nu(z_X))$ is orthogonal. 
Since the kernel is radial symmetric we have
$k_\perp(-u_X/b)=k_\perp(u_X/b)$.
Hence,
$$
I_b(X)=b^{-1}w(z_X)k_\perp(u_X/b)+o(b^{-1}).
$$

Recall $H_{b,h}(X,A)=h^{-1}K_A((a-A)/h)I_b(X)$. Using the uniform approximation above (the squared-integrand error is $o((bh)^{-2})$ on a region of volume $O(bh)$ and zero outside),
\begin{align*}
\E H_{b,h}^2={}&\frac1{b^2h^2}\iint K_A^2((a-t)/h)w(z_x)^2 k_\perp^2(u_x/b)f(x,t)\,dx\,dt +o((bh)^{-1}).
\end{align*}
For $x=z+u\nu(z)$,
$$
dx=J(z,u)\,du\,d\Hh (z),\qquad J(z,u)=1+O(|u|).
$$
Let $q=u/b$ and $r=(a-t)/h$, (with absolute Jacobian $bh$). This yields
\begin{align*}
bh\,\E H_{b,h}^2={}&\int_{\Gamma_a}w(z)^2\iint K_A^2(r)k_\perp^2(q)\\
&\quad\times f(z+bq\nu(z),a-hr)J(z,bq)\,dr\,dq\,d\Hh(z)+o(1).
\end{align*}
By continuity and dominated convergence,
$$
bh\,\E H_{b,h}^2\longrightarrow \|K_A\|_2^2\|k_\perp\|_2^2\int_{\Gamma_a}w(z)^2 f(z,a)\,d\Hh (z).
$$
A similar calculation without squaring, using the unit integrals of both kernels, gives
$$
\E H_{b,h}\longrightarrow\int_{\Gamma_a}w(z)f(z,a)\,d\Hh(z).
$$
Thus $bh(\E H_{b,h})^2=o(1)$, proving the stated variance limit.
The uniform convolution approximation gives $\|I_b\|_\infty=O(b^{-1})$,
and boundedness of $K_A$ gives $\|H_{b,h}\|_\infty=O((bh)^{-1})$.
For the weight in the proof of Theorem \ref{thm:clt}, substitution of $f(z,a)=vp(z)$ gives $V_v$.
\end{proof}

\bigskip

{\bf Proof of Theorem \ref{thm:double}}.
First we write
$$
\hat\psi_{\gamma,\delta} - \psi_{\gamma,\delta} =
\underbrace{\hat\psi_{\gamma,\delta} - \int F_\delta(\hat r,\hat f,\hat p) dP_X(x)}_{\Xi_1} +
\underbrace{\int F_\delta(\hat r,\hat f,\hat p) dP_X(x) - \psi_{\gamma,\delta}}_{\Xi_2}.
$$
Now $\Xi_1=O_P(n^{-1/2})=o_P((nh)^{-1/2})$
so we focus on $\Xi_2$.
By a Taylor expansion,
for some constant $C_{\gamma,\delta}$,
\begin{equation}\label{eq:remainder}
\left|F_\delta(\widehat r,\widehat f,\widehat p)-F_\delta(r,f,p)
 -F_r\Delta r-F_f\Delta f-F_p\Delta p\right|
\le C_{\gamma,\delta}(\Delta r^2+\Delta f^2+\Delta p^2)
\end{equation}
where $F_r, F_f, F_p$ are the partial derivatives
evaluated at $r,f,p$ and
$\Delta r = \hat r - r$ etc.
From the smoothness assumptions we get the standard bias bounds:
$$
\norm{\E\widehat f(\cdot,a)-f(\cdot,a)}_\infty+
\norm{\E\widehat r(\cdot,a)-r(\cdot,a)}_\infty=O(b^k+h^k),
\quad\norm{\E\widehat p-p}_\infty=O(b^k).
$$
Similarly, the variances follow.
For example,
recall that
$$
\widehat f(x,a)=\frac1n\sum_{i=1}^n
K_{X,b}(x-X_i)K_{A,h}(a-A_i).
$$
Then
\begin{align*}
\E\|\widehat f-\E\widehat f\|_{L^2(D)}^2
&=\int_D\operatorname{Var}\{\widehat f(x,a)\}\,dx =
\frac{1}{n}\int_D\operatorname{Var}\{K_{X,b}(x-X)K_{A,h}(a-A)\}\,dx\\
&\le\frac1n\E\left[K_{A,h}(a-A)^2
\int_D K_{X,b}(x-X)^2\,dx\right] \le\frac{\|K_X\|_2^2}{nb^d}\E[K_{A,h}(a-A)^2]\\
&=\frac{\|K_X\|_2^2}{nb^dh} \int K_A(v)^2p_A(a-hv)\,dv =O((nb^dh)^{-1}).
\end{align*}
Here we used
$\int_{\mathbb R^d}K_{X,b}(x-X)^2\,dx
=b^{-d}\|K_X\|_2^2$ and boundedness of the
marginal treatment density $p_A$ near $a$.
Similar calculations apply to $\hat r$ and $\hat p$.
Thus
\begin{align}\label{eq:L2}
\norm{\widehat f-f}_{L^2(D)}+
\norm{\widehat r-r}_{L^2(D)}&=O_{\Pp}\left(b^k+h^k+(nb^dh)^{-1/2}\right),\\
\norm{\widehat p-p}_{L^2(D)}&=O_{\Pp}\left(b^k+(nb^d)^{-1/2}\right)\nonumber
\end{align}
and
$\norm{\widehat f}_{\infty,D}+\norm{\widehat r}_{\infty,D}+\norm{\widehat p}_{\infty,D}=O_{\Pp}(1)$.
Let $A_n=b^k+h^k+(nb^dh)^{-1/2}$. By \eqref{eq:remainder} and \eqref{eq:L2}, the integrated second-order remainder is $O_{\Pp}(A_n^2)$. Under (iii),
\begin{equation}\label{eq:rate}
\sqrt{nh}\,A_n^2=o(1),\qquad
\sqrt{nh}\,(b^k+h^k)=o(1).
\end{equation}
Taylor expansion and  \eqref{eq:rate} yield
\begin{equation}\label{eq:linear}
\widehat\psi_{\gamma,\delta}-\psi_{\gamma,\delta}
=\int_D p(x)\big[F_r\Delta r+F_f\Delta f+F_p\Delta p\big](x)\,dx
+o_{\Pp}((nh)^{-1/2}).
\end{equation}
Set $u=f/p$ where $p>0$, and write $T=T_\delta(p)$. Direct differentiation gives
\begin{align*}
pF_r&=T G(u)=:g_r(x),\\
pF_f&=T\{(r/p)G'(u)+cs'(u)\}=:g_f(x),\\
pF_p&=pT_\delta'(p)\{(r/p)G(u)+c[s(u)-1]\}  -T\{(r/p)[G(u)+uG'(u)]+cu s'(u)\}=:g_p(x).
\end{align*}
Now
\begin{align*}
\int_D g_p(x)(\widehat p-p)(x)\,dx
&=\frac{1}{n}\sum_{i=1}^n\big[(K_{P,b}*g_p)(X_i)-\E(K_{P,b}*g_p)(X)\big]
+\int_D g_p(\E\widehat p-p)\,dx\\
&= O_P(n^{-1/2}) + O(b^k) + o_P( (nh)^{-1/2}).
\end{align*}

For $j\in\{r,f\}$ let
$g_{j,b}(z)=\int g_j(x)K_{X,b}(x-z)\,dx$, extending $g_j$ by zero
off $D$. The first two terms in \eqref{eq:linear} equal
\[
\frac1n\sum_{i=1}^n M_i-\int (g_r r+g_f f)\,dx,\qquad
M_i=K_{A,h}(a-A_i)\{Y_i g_{r,b}(X_i)+g_{f,b}(X_i)\}.
\]
The bias is $O(b^k+h^k)=o((nh)^{-1/2})$.
The zero-extended weights are bounded and uniformly continuous:
they are smooth functions of $r,f,p$ where $p>\delta$ and vanish
where $p\le\delta$. Hence
$\|g_{j,b}-g_j\|_\infty=o(1)$.
For $M_i^0=K_{A,h}(a-A_i)\{Y_i g_r(X_i)+g_f(X_i)\}$,
bounded outcomes and $h\E[K_{A,h}(a-A)^2]=O(1)$ imply
$h\E[(M_i-M_i^0)^2]=o(1)$. Therefore replacing $M_i$ by $M_i^0$
in the centered average costs $o_P((nh)^{-1/2})$.

Now
$G(u)+uG'(u)=s(u)/\gamma$, together with $s'(u)=-s(u)/\gamma$, gives
\begin{align*}
Yg_r+g_f
&=T\left\{YG(u)+\mu uG'(u)+cs'(u)\right\}\\
&=T\left\{G(u)(Y-\mu)+\frac{\mu-c}{\gamma}s(u)\right\}
=T_\delta(p)\Lambda_a(X,Y).
\end{align*}
We conclude
\begin{equation}\label{eq:AL}
\widehat\psi_{\gamma,\delta}-\psi_{\gamma,\delta}
=\frac1n\sum_{i=1}^n\left\{K_{A,h}(a-A_i)T_\delta(p(X_i))\Lambda_a(X_i,Y_i)
-\E[K_{A,h}(a-A)T_\delta(p(X))\Lambda_a(X,Y)]\right\}
+o_{\Pp}((nh)^{-1/2}).
\end{equation}
By (iv),
$$
h\,\operatorname{Var}\{K_{A,h}(a-A)T_\delta(p(X))\Lambda_a(X,Y)\}
\longrightarrow V_{\gamma,\delta}(a).
$$
The centered summands before averaging are bounded by $C/h$.
Since $nh\to\infty$, the Lindeberg condition holds, and
\eqref{eq:AL} gives the result.
$\Box$

\bigskip
\bigskip
\bigskip

{\bf Proof of Theorem \ref{thm:semi}}.
We first verify the rate for the ellipsoid estimator.
Put $k=d+1$ and $c_0=\E[R^2]/k>0$. Rotational symmetry gives
$\Sigma=\operatorname{Cov}(W)=c_0\Lambda$. Define
$R_{(n)}=\max_{1\le i\le n}R_i$. For all sufficiently small
$\epsilon>0$,
$$
\mathbb P(1-R_{(n)}>\epsilon)
\le\{1-\mathbb P(R>1-\epsilon)\}^n
\le \exp(-nc_R\epsilon^2).
$$
It follows that $1-R_{(n)}=\Op(n^{-1/2})$.
Since $W$ is bounded and $\Sigma$ is nonsingular,
$\overline W-\theta=\Op(n^{-1/2})$ and
$\widehat\Sigma-\Sigma=\Op(n^{-1/2})$ in operator norm.
Uniformly over the observed $W_i$, 
$$
\left|
(W_i-\overline W)^T\widehat\Sigma^{-1}(W_i-\overline W)
-(W_i-\theta)^T\Sigma^{-1}(W_i-\theta)
\right|=\Op(n^{-1/2}).
$$
Consequently, recalling $\xi=\max_i
(W_i-\overline W)^T\widehat\Sigma^{-1}(W_i-\overline W)$,
$$
\xi=R_{(n)}^2/c_0+\Op(n^{-1/2})
=1/c_0+\Op(n^{-1/2}),
\qquad
\widehat\Lambda=\xi\widehat\Sigma
=\Lambda+\Op(n^{-1/2}).
$$
Thus $\|\widehat\eta-\eta\|=\Op(n^{-1/2})$.
Since the center and positive definite shape matrix parameterize
ellipsoids locally Lipschitzly in Hausdorff distance, also
$H(\widehat{\mathcal S}_W,\mathcal S_W)=\Op(n^{-1/2})$.

Write $q=q_\tau(\cdot;\eta)$ and 
$\widehat q=q_\tau(\cdot;\widehat\eta)$.
Conditionally on the training sample, the evaluation-sample 
fluctuation in \eqref{eq:est:semi} is $\Op(n^{-1/2})$, because 
the summands are uniformly bounded in probability. It is 
therefore $\op((nh)^{-1/2})$.
Note that
$\sup_{x\in D}|\widehat q(x)-q(x)|\le C \|\widehat\eta-\eta\|=\Op(n^{-1/2})$
and
$$
\left|\int(\widehat\mu(x,a)-c)(\widehat q(x)-q(x))p_X(x)\,dx\right|
=\Op(n^{-1/2})=\op((nh)^{-1/2}).
$$
Thus the leading term is
\begin{equation}\label{eq:intreg}
I_n=\int q(x)\{\widehat\mu(x,a)-\mu(x,a)\}p_X(x)\,dx.
\end{equation}
On $C_\tau$ all kernel windows are eventually contained in the
positive-density interior. Here and below $f=f(\cdot,a)$ and $r=r(\cdot,a)$.
The stated local interior positivity, compactness of $C_\tau$,
and continuity imply $\inf_{C_\tau}f>0$ and
$\inf_{C_\tau}p_X>0$.
For sufficiently small $b,h$, all kernel windows contributing on
$C_\tau$ are contained in the neighborhood where these conditions
hold. Uniform kernel consistency therefore implies
\begin{equation}\label{eq:ratio}
\widehat\mu-\mu=\frac{\widehat r-r}{f}
-\frac{\mu(\widehat f-f)}{f}+\mathcal R_n,
\qquad
\sup_{C_\tau}|\mathcal R_n|
=\Op\left(\frac{\log n}{nb^dh}+b^{2s}+h^{2s}\right).
\end{equation}
Condition \eqref{eq:rates} makes the integrated remainder negligible after multiplication by $\sqrt{nh}$.

Insert \eqref{eq:ratio} into \eqref{eq:intreg}. Since $f(x,a)=p_X(x)\pi(a\mid x)$, the linear part is
\begin{align}
I_n&=\int\frac{q(x)}{\pi(a\mid x)}
\big[\widehat r(x,a)-r(x,a)-\mu(x,a)\{\widehat f(x,a)-f(x,a)\}\big]dx
+\op((nh)^{-1/2}).\label{eq:lin}
\end{align}
By Fubini's theorem, the centered stochastic part of \eqref{eq:lin} is an average of independent terms $H_{b,h}(X_i,A_i,Y_i)-\E H_{b,h}$, where
\begin{equation}\label{eq:H}
H_{b,h}(X,A,Y)=K_{A,h}(a-A)
\int K_{X,b}(x-X)\frac{q(x)}{\pi(a\mid x)}\{Y-\mu(x,a)\}\,dx.
\end{equation}
The remaining deterministic bias is $O(b^s+h^s)$ by the kernel moment 
conditions and the assumed smoothness of $r,f$ and the weight on 
$C_\tau$; it is negligible by \eqref{eq:rates}.

Let $L(x)=q(x)/\pi(a\mid x)$ on $C_\tau$, extended by zero outside the 
positive-density region. It is bounded and uniformly continuous. Then
$$
h\,\E\left[\left\{H_{b,h}(X,A,Y)
-K_{A,h}(a-A)L(X)\big(Y-\mu(X,a)\big)\right\}^2\right]\longrightarrow0.
$$
Its mean is $O(h^s)$.
A change of variables in $A$ yields
\begin{align*}
&h\,\E\left[K_{A,h}(a-A)^2L(X)^2\{Y-\mu(X,a)\}^2\right]\\
&\hspace{1cm}\longrightarrow
\|K_A\|_2^2\int L(x)^2\sigma^2(x,a)f(x,a)\,dx
=V_\tau.
\end{align*}
The mean-squared contribution is negligible after multiplication by $h$. Thus
$h\operatorname{Var}(H_{b,h})\to V_\tau$.
Bounded outcomes and bounded $L$ imply $|H_{b,h}|\le C/h$, so $nh\to\infty$ ensures the Lindeberg condition for the triangular array. Consequently,
$$
\sqrt{nh}\,\frac1n\sum_{i\in\mathcal I_1}
\{H_{b,h}(X_i,A_i,Y_i)-\E H_{b,h}\}
\xrightarrow{d}N(0,V_\tau).
$$
Combining this with the negligible bias, ratio remainder, 
support-estimation error, and evaluation-sample fluctuation proves 
the theorem. $\Box$

\end{document}